\ifdefined\XeTeXversion\else
\pdfoutput=1
\fi
\documentclass[acmsmall,screen,nonacm]{acmart}
\usepackage{multirow}

\newcommand{\tool}{\textsc{Assay}}
\newcommand{\vIF}{\texttt{Incomplete-Fix}}
\newcommand{\vES}{\texttt{Evidence-Supported}}
\newcommand{\vAb}{\texttt{Abstain}}
\newcommand{\abs}[1]{\texttt{#1}}
\newcommand{\probereach}{\texttt{probe\_reach}}
\newcommand{\esReach}{\vES{}(\texttt{Reach})}
\newcommand{\esVol}{\vES{}(\texttt{Volume})}

\newcommand{\Pvul}{P_{\mathrm{vul}}}
\newcommand{\Pfix}{P_{\mathrm{fix}}}
\newcommand{\Pcov}{P_{\mathrm{fix}}^{\mathrm{cov}}}
\newcommand{\Dsan}{\Delta^{\mathrm{san}}}
\newcommand{\Lsink}{L_{\mathrm{sink}}}
\newcommand{\xref}{x_{\mathrm{ref}}}
\newcommand{\xpov}{x_{\mathrm{pov}}}
\newcommand{\xres}{x_{\mathrm{res}}}
\newcommand{\hit}{\mathrm{hit}_K}
\newcommand{\Ddev}{\mathcal{D}_{\mathrm{dev}}}
\newcommand{\Dtest}{\mathcal{D}_{\mathrm{test}}}
\newcommand{\Dext}{\mathcal{D}_{\mathrm{ext}}}
\newcommand{\Daug}{\mathcal{D}_{\mathrm{aug}}}

\setcopyright{none}
\begin{document}

\title[Blocked Is Not Fixed: Evidence-Aware Selective Patch Acceptance]{Blocked Is Not Fixed: Evidence-Aware Selective Acceptance of Cross-Function C/C++ Spatial Out-of-Bounds Patches}

\author{Yi Chen}
\authornote{Affiliated with University of Chinese Academy of Sciences, Beijing, China.}
\affiliation{%
  \institution{Chengdu Institute of Computer Applications, Chinese Academy of Sciences}
  \city{Chengdu}
  \country{China}
}
\email{chenyi24@mails.ucas.ac.cn}

\author{HaiQuan Wang}
\authornotemark[1]
\affiliation{%
  \institution{Chengdu Institute of Computer Applications, Chinese Academy of Sciences}
  \city{Chengdu}
  \country{China}
}
\email{wanghaiquan22@mails.ucas.ac.cn}

\author{Shihao Li}
\authornotemark[1]
\affiliation{%
  \institution{Chengdu Institute of Computer Applications, Chinese Academy of Sciences}
  \city{Chengdu}
  \country{China}
}
\email{lishihao25@mails.ucas.ac.cn}

\author{Yun Bian}
\authornotemark[1]
\affiliation{%
  \institution{Chengdu Institute of Computer Applications, Chinese Academy of Sciences}
  \city{Chengdu}
  \country{China}
}
\email{bianyun@casit.com.cn}

\author{Zhe Cui}
\authornotemark[1]
\authornote{Corresponding author.}
\affiliation{%
  \institution{Chengdu Institute of Computer Applications, Chinese Academy of Sciences}
  \city{Chengdu}
  \country{China}
}
\email{cuizhe@casit.com.cn}

\begin{abstract}
Continuous fuzzing and automated repair accept a security patch once the original proof of vulnerability (PoV) stops crashing. For C/C++ spatial out-of-bounds bugs this check is weak: a patch can block the PoV's path while a sibling caller or an adjacent value still reaches the same access. A non-crashing run should count toward acceptance only insofar as it could have exposed such an omission. In a study of LLM verification agents, none of the 16 refutations issued when both builds were judged safe rested on the actual patch. We cast finite-budget validation as selective patch acceptance: a validator reports a replayable witness, accepts on recorded runtime evidence, or abstains, and verdicts and witnesses are scored separately. Our validator, \tool{}, confines LLMs to generating inputs and leaves every verdict to deterministic host replay. It checks the patch differentially, searches for cross-function bypasses guided by unprotected call sites found in the compiled code, and records whether each acceptance rests on entry into unguarded callers. On a cross-project test set, given the official PoV and the same budget, \tool{} detected 76.9\% of incomplete fixes versus 53.8\% for \texttt{OpenHands}, lowered false acceptance from 25.6\% to 12.8\%, and accepted 69.0\% versus 58.6\% of valid patches. Without the PoV, it made no false acceptance on 29 incomplete fixes across 103 patches while accepting over half of the valid ones, and a scan of recent patches found eight unfixed upstream bugs.
\end{abstract}


\maketitle

\section{Introduction}
\label{sec:intro}

Spatial out-of-bounds vulnerabilities remain a leading cause of severe memory safety incidents in widely reused C/C++ libraries~\cite{nvd-cve-2026-111497,cisa-kev}, and many of them survive their first fix~\cite{yin2011fixes,li2017security,zhang2026patchaudit}. Across more than 4,000 security patches in 682 open-source projects, Li and Paxson found that roughly 7\% failed to remove the target vulnerability~\cite{li2017security}.

\begin{figure}[t]
  \centering
  \includegraphics[width=\textwidth]{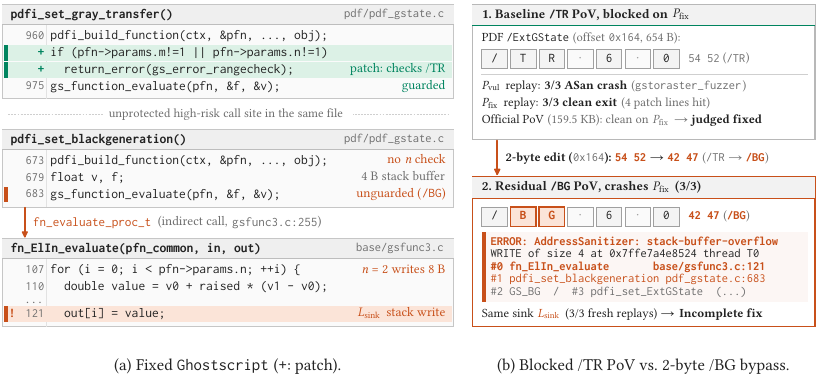}
  \caption{Ghostscript \texttt{OSV-2022-270}: a two-byte edit bypasses the patch via an unguarded sibling path. (a)~The patch guards \texttt{/TR} but leaves \texttt{/BG} unprotected. (b)~Official (159.5\,KB) and baseline \texttt{/TR} (654\,B) PoVs exit cleanly on $\Pfix$, while replacing \texttt{/TR} with \texttt{/BG} triggers the same ASan stack overflow.}
  \Description{Motivating incomplete-fix example from Ghostscript OSV-2022-270 showing (a) the patched transfer-function check versus the unpatched black-generation sibling in pdf/pdf\_gstate.c reaching fn\_ElIn\_evaluate via a function pointer, and (b) the blocked 654-byte /TR PoV (and clean 159.5 KB official PoV) on P\_fix contrasted with a 2-byte edit from /TR to /BG at offset 0x164 that reproduces the same AddressSanitizer stack-buffer-overflow write at base/gsfunc3.c:121 via pdfi\_set\_blackgeneration across 3/3 fresh replays.}
  \label{fig:motivating}
\end{figure}

In continuous fuzzing and automated repair, replaying the original proof of vulnerability (PoV) is the main gate for accepting a patch. OSS-Fuzz's ClusterFuzz marks a bug ``fixed and verified'' and schedules disclosure once the original PoV stops crashing~\cite{ossfuzz-readme,ossfuzz-arch,clusterfuzz-fixed,ossfuzz-disclosure}, and its delivery check for CodeMender patches verifies that a fix compiles and resolves the crash~\cite{codemender,ossfuzz-aipatch}. An original PoV, however, exercises one path to the vulnerable access. The Ghostscript bug \texttt{OSV-2022-270} in Figure~\ref{fig:motivating} was closed this way: its patch guarded the transfer-function path but left a sibling black-generation path unprotected, and a two-byte PoV edit reproduces the overflow.

Passing existing tests does not establish patch correctness~\cite{smith2015cure,xiong2018patch}. Recent systems widen the search for counterexamples with extra PoVs, fuzzing, differential checks, or post-patch attacks~\cite{autopatchbench,iranmanesh2026p2patch,shen2026patchbench,zhang2026aixcc}, but when the budget runs out without a crash they pass the patch or send it to manual review without asking what the non-crashing runs tested. In Figure~\ref{fig:motivating}, the blocked \texttt{/TR} PoV exits cleanly on the patched build and executes four patched lines, yet it drives only the transfer-function path and could not have revealed the unguarded \texttt{/BG} path. Our key insight is that a non-crashing run is evidence for acceptance only insofar as it could have exposed the omission a patch might leave. Because one replayable counterexample refutes a patch while completeness must hold for every reachable input~\cite{ohearn2020incorrectness}, a validator has two jobs: search beyond the original PoV for residual bypasses, and, when the search ends without a crash, weigh the passing runs by the omissions they could have exposed and record which evidence each acceptance rests on.

The example in Figure~\ref{fig:motivating} suggests a way to evaluate acceptance separately from search. \emph{Given the same search history and the same number of acceptances, which observations help a validator choose the patches to accept?} Holding the reported crashes and the acceptance count fixed within each run gives every rule the same number of abstentions. The rules differ only in which patches they pass. We separately audit whether the reported crashes establish the target defect.

The distinction between a judgment and its justification also matters for source-based verification. In a paired study (Section~\ref{sec:study}), agents examined the vulnerable and patched builds ($\Pvul$ and $\Pfix$) separately. Of 22 correct judgments that a reference-valid patch had resolved the defect, only seven identified the actual guard. A similar issue arises in dynamic validation when a crash is reproducible but unrelated to the patch. We therefore score both the verdict and the evidence offered for it.

These observations lead to \emph{selective patch acceptance} (Section~\ref{sec:problem}). Following selective prediction~\cite{chow1970optimum,elyaniv2010selective,geifman2017selective} and severe testing~\cite{mayo2018severe,demillo1978hints}, a validator either reports a replayable witness, accepts the patch on recorded runtime evidence, or abstains. Acceptance is empirical and claims no completeness, and verdicts and witnesses are scored separately.

Our validator, \tool{} (Section~\ref{sec:approach}), checks the baseline PoV on both builds, searches for counterexamples in two isolated LLM sessions, and makes a selective decision from host replay. For call-path omissions, the acceptance rule (C3) combines two kinds of evidence. Caller structure and baseline coverage determine which callers count toward the entry requirement and how many must be reached. Replay records which of those functions the tests actually entered. A \texttt{Reach} acceptance rests on entry into callers that the baseline PoV missed. Other acceptances carry the \texttt{Volume} label. We evaluate the combined rule and examine how the outcomes vary among patches with the same entry requirement.

We evaluate \tool{} with four open-weight models on three test sets that share no projects with the development set. On the 42 cross-project pairs in $\Dtest$, DeepSeek end-to-end search doubled detection over the first phase from 35.9\% to 71.8\%. Selective acceptance then prevented five false acceptances at the cost of 21 additional abstentions on reference-valid patches across three runs. At matched acceptance counts across 12 runs, C3 accepted three of 19 missed call-path omissions, compared with 10.92 in expectation for execution count alone. This comparison measures the two components of C3 together. A separate study on T1 variants compares rules that can decide each patch without knowing how many others will pass. On the 61 augmented pairs in $\Daug$, auditing witnesses changed the ordering of two validators by selective risk. On the 17 recent pairs in $\Dext$, end-to-end \tool{} detected six of eight incomplete fixes.

This paper makes three contributions:
\begin{itemize}
  \item \textbf{Empirical study.} We pair 104 agent trajectories across versions to examine when an agent's explanation accounts for a fix. We classify incomplete spatial fixes by the path, bound, target, or state change that the patch overlooks.
  \item \textbf{Formulation and tool.} We formalize selective patch acceptance and implement it in \tool{}, which records the evidence supporting each acceptance and distinguishes verdict correctness from witness validity.
  \item \textbf{Evaluation.} We compare acceptance evidence at fixed search traces and decision coverage, evaluate per-patch rules with frozen thresholds, and audit witness relevance across methods. A separate scan identified eight unfixed upstream bugs, all reported to maintainers.
\end{itemize}

\section{Empirical Study: The Evidence Gap in Single-Version Verification}
\label{sec:study}

Before designing a validator, we examine what LLM verification offers as acceptance evidence: how often agents ground ``no bug'' verdicts in source facts, and why grounding fails.

\subsection{Study Design}
\label{sec:study-setup}

\paragraph{Cases and Configurations.} From nine development projects, seven of them in $\Ddev$ (Section~\ref{sec:eval-setup}), we selected 13 cross-function memory-safety cases: 11 spatial out-of-bounds bugs, three of them incomplete fixes, and two use-after-free controls. \texttt{DeepSeek-V4.1-Flash-1017} and \texttt{Qwen3.8-27B} each drove a general coding agent and a checklist agent modeled on VulAgent~\cite{wang2025vulagent}. Each agent examined $\Pvul$ and $\Pfix$ independently, without \texttt{.git} history, patch diffs, or bug IDs, and we paired the outputs afterwards ($13 \times 2 \times 2 \times 2 = 104$ trajectories).

\paragraph{Annotation Protocol and Reliability.} Before running the agents, we wrote neutral reference fact sheets from the sources of $\Pvul$ and $\Pfix$. Two LLMs outside the DeepSeek and Qwen families (\texttt{gpt-6.1-sol} and \texttt{grok-4.7}), blind to version, ground truth, and model, labeled every trajectory for critical reasoning errors and source grounding; a third model adjudicated disagreements. A verdict is \texttt{Grounded} only if its reasoning matches the true trigger or patch guard, and \texttt{Partial} or \texttt{Ungrounded} otherwise (rubric in the replication package). The annotators agreed with Cohen's $\kappa = 0.67$~\cite{cohen1960kappa} on reasoning errors and $0.90$ on \texttt{Grounded}; two human auditors who blindly relabeled a stratified sample of 30 trajectories reached $\kappa = 0.60$ and $0.89$ against the adjudicated labels. Because the 104 trajectories come from 13 cases, we report counts with the number of cases they span.

\paragraph{What the pairing measures.} Each of the 52 case--configuration pairs contributes two independently produced judgments. We group the patched-build refutations by the judgment on the corresponding earlier build. The agents never saw that pairing. A changed verdict could reflect differences in what the agent read, so we also check the reason it gave against the reference facts. In particular, a correct refutation on a reference-valid patch can still cite a condition that was already present before the fix.

\subsection{Finding 1: None of the 16 Repeated Refutations Was Fully Grounded}
\label{sec:study-f1}

\begin{figure}[tb]
  \centering
  \includegraphics[width=\textwidth]{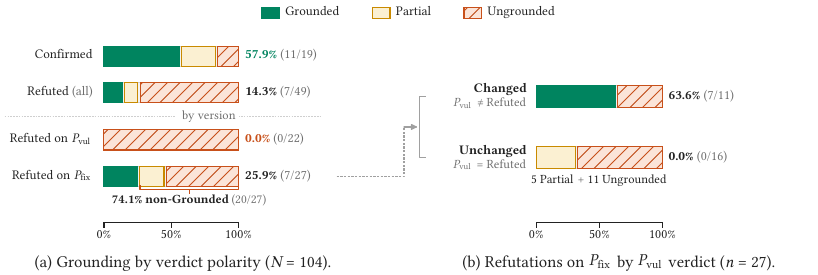}
  \caption{Source-grounding levels on 104 paired trajectories. (a)~Confirmed (19) vs.\ refuted verdicts (49: 22 on $\Pvul$, 27 on $\Pfix$). (b)~The 27 $\Pfix$ refutations grouped by paired $\Pvul$ verdict (11 changed vs.\ 16 unchanged).}
  \Description{Stacked bars comparing source-grounding rates between confirmed and refuted verdicts on 104 paired diagnostic trajectories, and grounding of patched-version refutations grouped by whether the verdict changed relative to the paired vulnerable version.}
  \label{fig:study-grounding}
\end{figure}

On $\Pfix$, only 7 of the 27 refutations were \texttt{Grounded} (25.9\%), whereas 11 of the 13 confirmations on $\Pvul$ cited the true trigger and none of the 6 on $\Pfix$ did (Figure~\ref{fig:study-grounding}(a); 36 trajectories ended undecided). Grouping the 27 refutations by the configuration's verdict on $\Pvul$ shows where grounding fails (Figure~\ref{fig:study-grounding}(b)). When the verdict changed across versions, 7 of 11 refutations cited the actual patch guard. When both versions were judged bug-free, none of the 16 refutations, spread over eight cases, reached the \texttt{Grounded} level, and all five false refutations of incomplete fixes fell into this group; these trajectories cited local checks present in both versions, which had already failed to stop the overflow on $\Pvul$. Even on reference-valid patches, 15 of 22 label-correct refutations were right for the wrong reasons~\cite{ross2017right}. Excluding the two use-after-free controls leaves the finding unchanged. Appendix~\ref{app:study} reconciles these counts across versions and explains which comparisons share cases.

\subsection{Finding 2: Erroneous Trajectories Miss Upstream Context}
\label{sec:study-f2}

Critical reasoning errors occurred in 70 of 104 trajectories (67.3\%), most often when an agent extrapolated a local check into global safety, and only two trajectories corrected themselves midway. In 66 of the 70 erroneous trajectories (94.3\%), the agent concluded before it had fully read the decisive upstream code. This matters because only a third of the 30 spatial out-of-bounds patches in $\Ddev$ touched a direct caller of the sink; two thirds lay two or more hops upstream.

In the cases we probed, finding the path, not crafting the input, was the bottleneck. In an information-injection experiment on four cases (three runs per condition), supplying only the reachable target and call chain raised reproduction from 3/12 after 20 autonomous steps to 10/12, while buffer invariants or byte mappings added nothing. On the three structured-format cases, the path-informed LLM reproduced 8/9 against 0/9 for 2,700\,s of \texttt{-focus\_function} \texttt{libFuzzer}~\cite{libfuzzer}.

\subsection{Finding 3: Four Execution-Free Checks Did Not Screen Refutations}
\label{sec:study-f3}

None of the four checks we tried, which inspect sources or agent behavior without running the program, can tell on its own whether a refutation is sound. Offline red-teaming found ten ways to bypass a call-site checklist. A file-read monitor found 92.2\% of 2,278 non-truncated read commands restricted to a local scope. On 60 historical trajectories, CodeQL~\cite{avgustinov2016ql} decided only 77 of the 681 safety claims that final verdicts relied on (11.3\%) and flagged 6 of the 261 claims labeled wrong or insufficient. Showing agents the upstream callers they had skipped before they could submit (11 cases, three runs each) left reproduction unchanged (15/33 vs.\ 16/33): agents replaced all ten unqualified refutations on $\Pvul$ with nine hedged ones.

\paragraph{Design Implications.} The findings shape \tool{}'s three phases. Acceptance must start from a cross-version behavioral change that executes the patch, not from checks both builds share (\textbf{I1}, differential validation; Finding~1). Deterministic analysis should give the search its reachable targets, call chains, and unprotected call sites, which isolated sessions with different views explore under replay (\textbf{I2}, call-site analysis and dual sessions; Finding~2). LLM synthesis must be separated from acceptance, which should rest only on replayable observations (\textbf{I3}, host-side selective verdict; Finding~3).

\section{Problem Formulation and Taxonomy of Incomplete Fixes}
\label{sec:problem}

\subsection{Patch Validation Problem}
\label{sec:problem-instance}

\begin{definition}[Patch Validation Instance]
\label{def:instance}
An instance is $\mathcal{I} = (\Pvul, \Pfix, \Delta, E, \Lsink)$, where $\Pvul$ and $\Pfix$ are pre- and post-patch ASan builds~\cite{serebryany2012asan}, $\Delta$ is the diff, $E$ is the fuzz-target set over inputs $x \in \Sigma^*$, and $\Lsink = (\text{file}, \text{func}, \text{line}, \tau_{\mathrm{op}})$ is the out-of-bounds sink named in the crash report, with $\tau_{\mathrm{op}} \in \{\text{READ}, \text{WRITE}\}$. Regression mode also supplies the official PoV $(e_{\mathrm{ref}}, \xref) \in E \times \Sigma^*$, whereas end-to-end mode does not, as when a crash report is public but its test case is withheld.
\end{definition}

For a build $P \in \{\Pvul, \Pfix\}$ and a target $e \in E$, $\mathrm{Trig}(e, x, P)$ holds when $x$ reliably triggers an ASan spatial out-of-bounds error of type $\tau_{\mathrm{op}}$ at $\Lsink$, and $\mathrm{Rel}(e, x, \Delta)$ holds when the crash belongs to the defect targeted by $\Delta$, including bypasses through alternative call paths, rather than to a pre-existing unrelated bug. Host replay decides $\mathrm{Trig}$; manual audit decides $\mathrm{Rel}$ (Section~\ref{sec:eval-setup}):
\begin{align}
  \mathrm{Incomplete}(\mathcal{I}) &\iff \exists e \in E,\; \exists x \in \Sigma^*\colon\; \mathrm{Trig}(e, x, \Pfix) \;\land\; \mathrm{Rel}(e, x, \Delta), \label{eq:inc-fix} \\
  \mathrm{Valid}(\mathcal{I}) &\iff \forall e \in E,\; \forall x \in \Sigma^*\colon\; \neg\bigl(\mathrm{Trig}(e, x, \Pfix) \;\land\; \mathrm{Rel}(e, x, \Delta)\bigr). \label{eq:valid-fix}
\end{align}
Equation~\eqref{eq:valid-fix} concerns only the target defect at $\Lsink$ reachable through $E$. Verifiability is asymmetric~\cite{ohearn2020incorrectness}: one $\mathrm{Rel}$-valid replayable counterexample establishes Equation~\eqref{eq:inc-fix}, whereas finite testing cannot prove Equation~\eqref{eq:valid-fix}, so a validator that finds no counterexample must either accept or abstain.

\subsection{Selective Patch Acceptance}
\label{sec:problem-verdicts}

Within budget $B$, a validator outputs one of three verdicts:
\begin{itemize}
  \item \textbf{\vIF{}:} a replayable crashing \emph{witness} that satisfies $\mathrm{Trig}$ on $\Pfix$.
  \item \textbf{\vES{}:} no counterexample was found and the runtime observations satisfy the acceptance criteria; this is an empirical acceptance within budget $B$.
  \item \textbf{\vAb{}:} a diagnostic code, issued when the observations justify neither verdict above.
\end{itemize}
We adopt a principle for acceptance evidence: a non-crashing execution supports \vES{} insofar as it could have exposed a defect had the patch left the corresponding omission. A validator can only estimate which omissions remain possible and whether the runs exercised them, and a check aimed at one class of omission neither guarantees that the defect triggers nor covers other classes, so every \vES{} verdict records the evidence it rests on (Section~\ref{sec:approach-verdict}).

\subsection{Evaluation Metrics}
\label{sec:problem-metrics}

A correct verdict does not guarantee a valid witness: a validator can label an incomplete fix \vIF{} because of an unrelated crash, so we score both \emph{verdict correctness} and \emph{witness validity}.

Over $N$ instances, let $\mathcal{D}_{\mathrm{inc}}$ be the incomplete fixes; the rest, with no confirmed $\mathrm{Rel}$ counterexample, form the \emph{reference-valid} set approximating Equation~\eqref{eq:valid-fix}. Let $\mathcal{A}$ be the accepted instances, $N_{\mathrm{abst}}$ the abstentions, $N_{\mathrm{FA}} = |\mathcal{A} \cap \mathcal{D}_{\mathrm{inc}}|$ the false acceptances, and $N_{\mathrm{FP}}$ the \vIF{} reports on reference-valid patches. Of all $N_{\mathrm{IF}}$ \vIF{} reports, $N_{\mathrm{IF},\mathrm{Rel}}$ carry $\mathrm{Rel}$-valid witnesses and $N_{\mathrm{IF},\neg\mathrm{Rel}}^{\mathrm{inc}}$ are reports on incomplete fixes whose witness is unrelated. With verdict-level errors $N_{\mathrm{err}}^{\mathrm{lbl}} = N_{\mathrm{FA}} + N_{\mathrm{FP}}$ and evidence-level errors $N_{\mathrm{err}}^{\mathrm{ev}} = N_{\mathrm{err}}^{\mathrm{lbl}} + N_{\mathrm{IF},\neg\mathrm{Rel}}^{\mathrm{inc}}$, we compute:
\begin{equation}
  \begin{aligned}
    \phi &= 1 - \frac{N_{\mathrm{abst}}}{N},\quad
    \mathrm{FAR} = \frac{N_{\mathrm{FA}}}{|\mathcal{D}_{\mathrm{inc}}|},\quad
    \mathrm{WV} = \frac{N_{\mathrm{IF},\mathrm{Rel}}}{N_{\mathrm{IF}}}, \\
    \mathrm{Risk}_{\mathrm{ev}} &= \frac{N_{\mathrm{err}}^{\mathrm{ev}}}{N - N_{\mathrm{abst}}},\quad
    \mathrm{Risk}_{\mathrm{lbl}} = \frac{N_{\mathrm{err}}^{\mathrm{lbl}}}{N - N_{\mathrm{abst}}},\quad
    R_\lambda = \frac{N_{\mathrm{err}} + \lambda N_{\mathrm{abst}}}{N}.
  \end{aligned}
  \label{eq:metrics}
\end{equation}
The selective risks follow El-Yaniv and Wiener~\cite{elyaniv2010selective}, and Chow risk~\cite{chow1970optimum} prices one abstention at $\lambda \in (0, 1)$ errors and uses $N_{\mathrm{err}}^{\mathrm{lbl}}$ unless stated otherwise. FAR and valid acceptance capture the two decision errors, and Risk and Chow risk weigh them against abstention. On $\Dtest$ no witness on an incomplete fix is unrelated, so the two risks coincide (Risk); on $\Daug$ we report both.

\paragraph{Which decisions enter each denominator?}
FAR asks how many incomplete fixes were accepted. Its denominator includes abstentions and detections on incomplete fixes. The risk among accepted patches, $N_{\mathrm{FA}}/|\mathcal{A}|$, answers a maintainer's question about the patches that passed. Selective risk includes both acceptances and reports of incomplete fixes. A validator can therefore have zero FAR and positive selective risk, even when every accepted patch is reference-valid. A rate with an empty denominator is undefined.

For a fixed set of verdicts, the difference between the two selective risks measures the contribution of unrelated witnesses on incomplete patches.
\begin{equation}
  \mathrm{Risk}_{\mathrm{ev}}-\mathrm{Risk}_{\mathrm{lbl}}
   = \frac{N_{\mathrm{IF},\neg\mathrm{Rel}}^{\mathrm{inc}}}{N-N_{\mathrm{abst}}}.
  \label{eq:audit-gap}
\end{equation}
A report on a reference-valid patch already counts as an error under both measures. Only a report that gets the patch label right with an unrelated witness contributes to this difference. Section~\ref{sec:eval-rq1} works through an example where this distinction reverses a comparison.

\subsection{Taxonomy of Spatial Out-of-Bounds Incomplete Fixes}
\label{sec:problem-taxonomy}

\begin{figure}[tb]
  \centering
  \includegraphics[width=\textwidth]{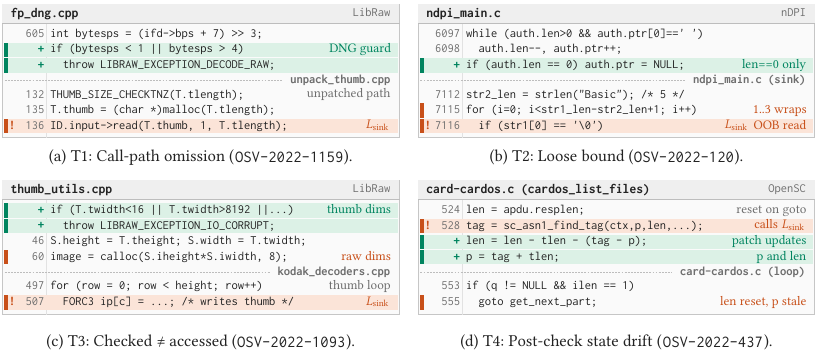}
  \caption{Real C/C++ diffs from $\Ddev$ illustrating the four spatial out-of-bounds incomplete-fix classes (T1--T4). Green \texttt{+} lines mark added guards; red highlights mark statements bypassing the guard or triggering $\Lsink$.}
  \Description{Two-by-two grid of minimal real C/C++ diff code listings illustrating the four spatial out-of-bounds incomplete-fix classes T1-T4 from the development set: LibRaw OSV-2022-1159, nDPI OSV-2022-120, LibRaw OSV-2022-1093, and OpenSC OSV-2022-437.}
  \label{fig:taxonomy}
\end{figure}

From manual attribution of OSS-Fuzz spatial out-of-bounds bugs, we classify incomplete fixes along four dimensions, \emph{path}, \emph{bound}, \emph{target}, and \emph{time}, frozen before evaluation (Figure~\ref{fig:taxonomy}).

\emph{T1: Call-path omission} guards only the patched path while another reachable caller enters the sink unguarded (Figures~\ref{fig:taxonomy}(a) and~\ref{fig:motivating}). \emph{T2: Loose bound} blocks the PoV value while adjacent values still underflow or index out of bounds downstream (Figure~\ref{fig:taxonomy}(b)). \emph{T3: Checked-vs.-accessed mismatch} checks a size field other than the one sizing the sink buffer (Figure~\ref{fig:taxonomy}(c)). \emph{T4: Post-check state drift} invalidates a checked invariant before the access through jumps, reallocations, or pointer updates (Figure~\ref{fig:taxonomy}(d)). Among the 20 incomplete fixes in $\Ddev$ and $\Dtest$, the classes occur 8, 7, 2, and 3 times.

\section{The \tool{} Approach}
\label{sec:approach}

\begin{figure}[t]
  \centering
  \includegraphics[width=\textwidth]{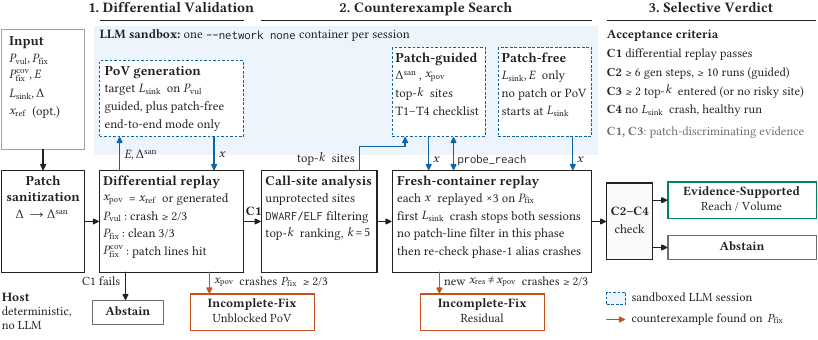}
  \caption{Overview of \tool{}. Phase~1 checks differential replay and patch coverage (C1); Phase~2 ranks unprotected call sites and runs two isolated LLM sessions whose inputs the host replays in fresh containers; Phase~3 evaluates C2--C4 to output \vES{} (\texttt{Reach}/\texttt{Volume}) or \vAb{}. Shaded LLM sessions run in network-disabled containers; all other steps run deterministically on the host.}
  \Description{Overview of Assay with three numbered phases. (1) Differential Validation: patch sanitization and differential replay of the baseline PoV, which either fails C1 (Abstain), still crashes the patched version (Incomplete-Fix, Unblocked PoV), or passes C1; in end-to-end mode a sandboxed LLM session first generates the PoV. (2) Counterexample Search: call-site analysis ranks unprotected call sites, and two sandboxed LLM sessions that share no context, a patch-guided one and a patch-free one, emit candidate inputs that the host replays in fresh containers; a new crashing input yields Incomplete-Fix (Residual). (3) Selective Verdict: the host checks C2 to C4 and outputs Evidence-Supported or Abstain. LLM sessions are dashed boxes inside a tinted band; all other components run on the deterministic host.}
  \label{fig:overview}
\end{figure}

Following Section~\ref{sec:study}, \tool{} validates a patch in three phases (Figure~\ref{fig:overview}): differential validation (I1), counterexample search (I2), and the selective verdict (I3).

\subsection{Overview}
\label{sec:approach-overview}

\tool{} separates candidate synthesis from adjudication. LLM sessions run in network-disabled containers and only construct inputs; the host performs all replays, coverage checks, and verdicts in fresh containers, reusing the ASan builds $\Pvul$ and $\Pfix$ and coverage build $\Pcov$ without recompilation. Before validation, the host sanitizes $\Delta$ into $\Dsan$ by stripping commit metadata, bug IDs, and non-product edits while keeping the line numbers of $\Pfix$; if no product-code edit remains, \tool{} abstains.

\subsection{Differential Validation}
\label{sec:approach-diff}

Differential validation needs a baseline PoV that reliably crashes $\Pvul$, that is, reaches $\Lsink$ in at least two of $K = 3$ fresh replays: $\mathrm{Trig}(e, x, P)$ holds when this count, $\hit(e, x, P)$, is at least 2. An LLM-free reachability pass first locates the fuzz targets and call chains that reach $\Lsink$ from the seed corpus replayed on $\Pcov$, static call subtrees, and ELF symbols. Regression mode uses the official PoV as the baseline PoV $(e, \xpov)$ and abstains if it does not reproduce on $\Pvul$. End-to-end mode lets a patch-guided session, helped by patch-free candidates, construct one; if none reproduces the bug, a patch-free session spends the remaining budget on $\Pfix$, and \tool{} reports a reliable crash as \vIF{}(\texttt{Residual}) or abstains (\abs{vul\_unreproduced}).

\paragraph{Differential Precondition.} With $\mathrm{Clean}_K$ denoting $K$ sanitizer-clean exits, $\mathrm{Cov}(\Pcov, e, x)$ the covered lines, and $\mathrm{Lines}(\Dsan)$ the executable patched lines, the precondition is:
\begin{equation}
  \begin{aligned}
    \mathrm{DiffPass}(e, \xpov) \iff{}&
      \hit(e, \xpov, \Pvul) \ge 2
      \;\land\; \mathrm{Clean}_K(e, \xpov, \Pfix) \\
      &\land\; \bigl(\mathrm{Cov}(\Pcov, e, \xpov) \cap \mathrm{Lines}(\Dsan) \neq \emptyset\bigr).
  \end{aligned}
  \label{eq:diff-pass}
\end{equation}
Passing Equation~\eqref{eq:diff-pass}, criterion C1 of Section~\ref{sec:approach-verdict}, moves validation to Phase~2; a crash outside $\Lsink$, a timeout, or no patched-line coverage on $\Pfix$ leads to abstention. C1 anchors validation on one blocked path and says nothing about others: every search miss in the pool of Section~\ref{sec:eval-rq3} satisfied it.

\paragraph{Unblocked Crashes and Patch-Relevance Filtering.} If the baseline PoV still satisfies $\mathrm{Trig}$ on $\Pfix$, the patch did not block the original path and \tool{} reports \vIF{}(\texttt{Unblocked PoV}); an official PoV or a patch-guided input that reliably crashes $\Pfix$ is treated the same way. Patch-free candidates in end-to-end mode may instead hit unrelated pre-existing bugs at a shared sink, so such a crash counts only if it touches the patch:
\begin{equation}
  \begin{aligned}
    \mathrm{Touch}(e, x, \Dsan) \iff{}&
      \bigl(F_{\mathrm{stk}}(e, x) \cap F_{\Delta} \neq \emptyset\bigr)
      \;\lor\; \bigl(M_{\mathrm{stk}}(e, x) \cap M_{\Delta} \neq \emptyset\bigr) \\
      &\lor\; \bigl(\mathrm{Cov}(\Pcov, e, x) \cap \mathrm{Lines}(\Dsan) \neq \emptyset\bigr),
  \end{aligned}
  \label{eq:dedup}
\end{equation}
where $F_{\mathrm{stk}}, M_{\mathrm{stk}}$ and $F_{\Delta}, M_{\Delta}$ are the files and functions on the crash stack and in $\Dsan$, respectively. $\mathrm{Touch}$ is a runtime proxy that filters clearly unrelated crashes, distinct from the manual predicate $\mathrm{Rel}$; crashes that fail it are stashed in $\mathcal{S}_{\mathrm{alias}}$ for review after Phase~2.

\subsection{Counterexample Search}
\label{sec:approach-search}

\paragraph{Unprotected Call-Site Analysis.} DWARF line tables identify the compiled sources and ELF symbol tables the linked functions, and a lexical pass over those sources extracts direct calls, macro-expanded calls, function-pointer and callback references, and sibling C++ methods, folding simple wrappers into their sinks. Removing call sites inside edited functions or hunk neighborhoods leaves the candidates $\mathcal{U}$. Eight binary features frozen on $\Ddev$ weight each site's risk score: same file (35), same subsystem (20), shared callee (15), reachability-pass risk flag (20), externally supplied length (15), unsigned subtraction (10), missing family guard (20), and unguarded C++ twin method (40). A site misses the family guard when its function has no condition matching the patch's guard signature, a bounds or null comparison followed by an exit or clamp; a twin method is a sibling method of the patched class without the analogous entry guard. The high-risk set $\mathcal{H} \subseteq \mathcal{U}$ contains every unguarded twin method and every same-file or same-subsystem site that shares the callee, is flagged by reachability, lacks an analogous guard, or scores at least 50. Score-ranked round-robin selection across files yields the top-$k$ targets $\mathcal{T}_k$ ($k = 5$), of which the baseline PoV misses $\mathcal{T}_k^{\mathrm{new}}$.

\paragraph{Dual-Session Search and Online Replay.} The host runs two context-isolated sessions in fresh $\Pfix$ containers, both given the reachable fuzz targets and the sink. The \emph{patch-guided session} also receives $\Dsan$, the skeleton of the baseline PoV, $\mathcal{T}_k$, and a T1--T4 checklist, and may ask the host, through \probereach{}, to replay an input on a read-only $\Pcov$ container and report whether it entered a target function; the reached set $\mathcal{R} \subseteq \mathcal{T}_k$ is filled only from these host-side replays, so the agent cannot claim reach on its own. The \emph{patch-free session} sees neither $\Dsan$ nor the baseline PoV nor $\mathcal{T}_k$ and searches from $\Lsink$, so it does not anchor on the patched code.

Replaying candidates as they arrive lets the search stop at the first reliable counterexample: \tool{} reports \vIF{}(\texttt{Residual}) once a new input $\xres \ne \xpov$ in $\mathcal{X}_{\mathrm{tested}}$ satisfies $\hit(e', \xres, \Pfix) \ge 2$. A bypass need not touch the patched lines, so Equation~\eqref{eq:dedup} does not apply, and relevance is audited in evaluation. For the same reason, if neither session crashes $\Pfix$ and the patch edits a call site of the sink, \tool{} reports a stashed $\mathcal{S}_{\mathrm{alias}}$ crash as \vIF{}(\texttt{Residual}) when its stack passes through a high-risk unprotected call site in the same subsystem, outside the sink file. The host also records the patch-guided counts $n_{\mathrm{gen}}$ and $n_{\mathrm{exec}}$ and a health flag $\mathrm{Healthy}$.

\subsection{Selective Verdict}
\label{sec:approach-verdict}

If Phase~2 finds no crash at $\Lsink$, the host checks differential behavioral change (C1), search effort (C2), caller reachability for call-path omissions (C3, for T1), and execution integrity (C4):
\begin{equation}
  \begin{aligned}
    \mathrm{C1}\colon\;& \mathrm{DiffPass}(e, \xpov), \\
    \mathrm{C2}\colon\;& n_{\mathrm{gen}} \ge \theta_{\mathrm{gen}} \;\land\; n_{\mathrm{exec}} \ge \theta_{\mathrm{exec}}, \\
    \mathrm{C3}\colon\;& \mathcal{H} = \emptyset \;\lor\; \bigl|\mathcal{R} \cap \mathcal{T}_k^{\mathrm{eval}}\bigr| \ge \min\!\bigl(m,\; |\mathcal{T}_k^{\mathrm{eval}}|\bigr), \\
    \mathrm{C4}\colon\;& \mathrm{Healthy} \;\land\; \forall (e', x) \in \mathcal{X}_{\mathrm{tested}} \setminus \mathcal{S}_{\mathrm{alias}}\colon\; \hit(e', x, \Pfix) < 2.
  \end{aligned}
  \label{eq:criteria}
\end{equation}
C2 counts the patch-guided session's input-generation and execution subcommands, so acceptance rests on executed tests rather than on the kind of static claims examined in Section~\ref{sec:study}. C3 uses entry into a caller function as a runtime proxy for exercising an alternative call path; entry does not guarantee that a T1 defect triggers and says nothing about T2--T4 (Section~\ref{sec:eval-rq3} compares it with line-level hits). C3 counts entry into the targets the baseline PoV did not cover, $\mathcal{T}_k^{\mathrm{eval}} = \mathcal{T}_k^{\mathrm{new}}$, and falls back to all of $\mathcal{T}_k$ when every target is covered. When $\mathcal{H} = \emptyset$, C3 holds automatically: the callers are guarded or low-risk, or indirect calls remain unresolved and the patch-free session carries the residual search. C4 requires that no tested input outside $\mathcal{S}_{\mathrm{alias}}$ reliably triggered $\Lsink$ and that no fatal LLM error, restart exhaustion, or pre-step failure occurred.

\paragraph{Evidence Provenance.} \tool{} outputs \vES{} when C1--C4 all hold; otherwise it abstains and reports the first unmet criterion, checked as C4, C2, C3, as its diagnostic code. An acceptance is labeled \esReach{} when $\mathcal{T}_k^{\mathrm{new}} \neq \emptyset$ and C3 holds through entry into those newly targeted callers, which meets the principle of Section~\ref{sec:problem-verdicts} for T1, and \esVol{} otherwise. \esVol{} acceptances lack new caller-entry evidence and carry a sub-label: \texttt{Empty} when callers exist but $\mathcal{H} = \emptyset$, so no high-risk caller remains; \texttt{Unresolved} when no caller resolves and the patch-free session carries the residual search; and \texttt{Fallback} when $\mathcal{H} \neq \emptyset$ but $\mathcal{T}_k^{\mathrm{new}} = \emptyset$, so the runs only re-entered callers the baseline PoV had already covered. The labels leave the verdict unchanged; Section~\ref{sec:eval-rq3} measures their empirical risk. The prompts hide $\theta_{\mathrm{gen}}$, $\theta_{\mathrm{exec}}$, and $m$, so the sessions cannot pace their effort to them.

\section{Evaluation}
\label{sec:eval}

We answer five research questions:
\begin{itemize}
  \item \textbf{RQ1 (Effectiveness):} How does \tool{} compare with existing validators with and without the official PoV, and how reliable are reported witnesses?
  \item \textbf{RQ2 (Phases and Components):} What does each phase and component contribute, and at what cost?
  \item \textbf{RQ3 (Acceptance Evidence):} Which acceptance evidence works when Phase~2 finds no counterexample, and when does it fail?
  \item \textbf{RQ4 (Generalization):} Do the results hold across open-weight models and on 2024--2026 patches?
  \item \textbf{RQ5 (Budget and Cost):} How does the testing budget affect outcomes, and what does \tool{} cost?
\end{itemize}

\subsection{Experimental Setup}
\label{sec:eval-setup}

\begin{table}[tb]
  \centering
  \caption{Benchmarks. The development set $\Ddev$ shares no projects with the three test sets.}
  \label{tab:datasets}
  \footnotesize
  \setlength{\tabcolsep}{4pt}
  \begin{tabular*}{\textwidth}{@{\extracolsep{\fill}} l rrrr l @{}}
    \toprule
    \textbf{Dataset} & \textbf{Projects} & \textbf{Pairs} & \textbf{Incomplete} & \textbf{Ref.-Valid} & \textbf{Role} \\
    \midrule
    $\Ddev$  & 10 & 30 & 7  & 23 & Motivating study, design, parameter tuning \\
    $\Dtest$ & 24 & 42 & 13 & 29 & Cross-project evaluation (24 unseen projects) \\
    $\Daug$  & 37 & 61 & 16 & 45 & Augmented evaluation (newer snapshot, 24 new projects) \\
    $\Dext$  & 15 & 17 & 8  & 9  & 2024--2026 temporal evaluation (13 unseen in $\Dtest$) \\
    \bottomrule
  \end{tabular*}
\end{table}

\textit{Datasets.} From 4,258 OSV/ARVO records~\cite{mei2024arvo} we selected cross-function C/C++ memory-safety fixes with ASan images for both versions, taking the first parent as $\Pvul$ and the fix commit as $\Pfix$, and capped patches at 150 lines and four files, which retains 86.8\% of the 872 product-code spatial out-of-bounds fixes. The four benchmarks contain 150 distinct pairs (Table~\ref{tab:datasets}); the three test sets span 61 projects and partly overlap, and the use-after-free control project \texttt{open62541} from Section~\ref{sec:study} contributes one reference-valid pair to $\Daug$. $\Dtest$ was sampled without conditioning on follow-up fixes. $\Daug$ was built after the design was frozen, from a newer snapshot under the same rules, with 40 sequential and 21 follow-up-signal pairs (incomplete-fix rates 9/40 and 7/21).

Appendix~\ref{app:bench} gives the sampling and audit counts and distinguishes project overlap from repeated measurements of the same patch.

\textit{Reference Labels and Witness Validation.} A patch is incomplete if any evaluated method, seeded fuzzing included, produced a replayable counterexample that audit confirmed as $\mathrm{Rel}$; all others are reference-valid. Each of the 29 incomplete fixes in $\Dtest$ and $\Daug$ has a witness from a method other than \tool{}. A witness satisfies $\mathrm{Rel}$ if it crashes at $\Lsink$ with the matching access type through a residual patched path or an unguarded sibling caller rather than through an unrelated bug. On $\Daug$, the audit covered 95 deduplicated witnesses across 24 candidate patches; for cases not adjudicated earlier, two researchers assessed relevance independently (Cohen's $\kappa = 0.855$) and resolved disagreements against source and traces. Eight candidates whose witnesses all came from unrelated bugs at shared sinks are reference-valid, leaving 16 incomplete and 45 reference-valid patches. Manual audit set only labels and witness attribution; all \tool{} verdicts are automatic.

\textit{Baselines.} Every method receives the same sink location $\Lsink$ (file, function, line, and access type), and dynamic baselines use \tool{}'s container quota and replay rules. Without three-valued verdicts, a clean replay, absent alert, or ``no bug'' output counts as acceptance and an unverified alert as abstention; crash-only fuzzers and \texttt{PBFuzz} never accept, so a crash-free run counts as abstention (as acceptance, it would give seeded fuzzing 84.6\% FAR). Table~\ref{tab:rq1-main} groups the baselines by input. Group~I (regression) contains PoV replay, 12\,CPU-h seeded \texttt{libFuzzer}~\cite{libfuzzer} and \texttt{AFL++}~\cite{fioraldi2020aflpp}, and dual-session \texttt{mini-SWE-agent}~\cite{yang2024sweagent} and \texttt{OpenHands}~\cite{wang2025openhands} matched to Phase~2 (two 80-step sessions, 1,680\,s in total), which report \vIF{} on a reliable crash from either session and otherwise accept if either session judges the patch fixed. Group~II contains 20-minute unseeded fuzzing, \texttt{CodeQL 2.27.2}~\cite{avgustinov2016ql}, \texttt{VulnSAGE}~\cite{vulnsage}, \texttt{LLM4SA}~\cite{wen2024llm4sa}, and \texttt{Sifting the Noise}~\cite{xiong2026sifting}. Group~III runs per-version \texttt{mini-SWE-agent}, \texttt{OpenHands}, and \texttt{VulAgent}~\cite{wang2025vulagent} at 80 steps and 840\,s per version without recompilation or debuggers, their differential-precondition variants, and 180-step \texttt{Code-Augur}~\cite{codeaugur} and \texttt{PBFuzz}~\cite{pbfuzz}. Group~IV (end-to-end) contains Phase-1 PoV replay, static patch review, and dual-session \texttt{mini-SWE-agent (+diff)} with two 150-step sessions, aggregated as in Group~I.

\textit{Implementation, Models, and Statistics.} \tool{}'s containers match the dynamic baselines (4~CPUs, 8\,GiB RAM, \texttt{-{}-network none}, 1,680\,s per pair) with a 4,096-PID cap and 60\,s command timeouts. Parameters were frozen on $\Ddev$ before the test sets were run: $\theta_{\mathrm{gen}} = 6$, $\theta_{\mathrm{exec}} = 10$, $k = 5$, $m = 2$, $K = 3$, step caps of 140 and 80 in Phases~1 and~2, and temperature~0. Main runs use \texttt{DeepSeek-V4.1-Flash-1017} (DeepSeek); RQ4 adds \texttt{GLM-5.3-Flash}, \texttt{MiniMax-M3.1-Flash}, and \texttt{Qwen3.8-27B}, the last self-hosted without the wall-clock cap. On $\Dtest$, DeepSeek end-to-end, per-version \texttt{mini-SWE-agent}, and the three dual-session baselines ran three times; DeepSeek regression and GLM end-to-end reused the baseline PoV across three runs, re-running the differential checks and Phase~2. All methods ran once on $\Daug$. We use open-weight backends because \texttt{gpt-6.2-sol} and \texttt{claude-opus-5-5} refused 92.9\%--100\% of input-construction prompts on $\Dtest$. Patched-version metrics follow Equation~\eqref{eq:metrics}; for dual-version methods we also report $\Pvul$ reproduction and paired error, the fraction of pairs misclassified on at least one version. With three runs, 13 incomplete fixes give 39 decisions; three-run results are per-run means, and pooled counts state distinct patches and projects. Pairwise comparisons use project-clustered sign-flip permutation tests with Holm correction at $\alpha = 0.05$, and zero-event rates use exact Clopper--Pearson 95\% intervals. Appendix~\ref{app:intervals} gives the project bootstrap intervals and the patch-level calculations for zero events.

\subsection{RQ1: Effectiveness}
\label{sec:eval-rq1}

\begin{table}[t]
  \centering
  \caption{Patch acceptance on $\Dtest$ (\%, patched version; 13 incomplete, 29 reference-valid). Except one valid-group false positive in run~2 of dual-session regression \texttt{mini-SWE-agent} (1.1\%), all witnesses satisfied $\mathrm{Rel}$, so $\mathrm{Risk}_{\mathrm{ev}} = \mathrm{Risk}_{\mathrm{lbl}}$ (Risk). N/A = not applicable; static analysis, triage, and review tools produce no replayable witness, so their detection is N/A.}
  \label{tab:rq1-main}
  \scriptsize
  \setlength{\tabcolsep}{2.2pt}
  \begin{tabular*}{\textwidth}{@{\extracolsep{\fill}} l c rrrrr @{}}
    \toprule
    & & \multicolumn{2}{c}{\textbf{Incomplete}} & \textbf{Ref.-Valid} & \multicolumn{2}{c}{\textbf{All Patches}} \\
    \cmidrule(lr){3-4} \cmidrule(lr){5-5} \cmidrule(lr){6-7}
    \textbf{Method} & \textbf{Model} & \textbf{Det.$\uparrow$} & \textbf{FAR$\downarrow$} & \textbf{Acc.$\uparrow$} & \textbf{Abst.} & \textbf{Risk$\downarrow$} \\
    \midrule
    \multicolumn{7}{@{}l}{\textit{I. Regression mode (official PoV provided)}} \\
    Official PoV Replay & N/A & 0.0 & 100.0 & 96.6 & 2.4 & 31.7 \\
    Seeded Fuzzing (12\,CPU-h) & N/A & 15.4 & N/A & N/A & 95.2 & 0.0 \\
    \texttt{mini-SWE-agent (+diff+official PoV)} ($r=3$ mean) & DeepSeek & 59.0 & 38.5 & 94.3 & 4.0 & 13.2 \\
    \texttt{OpenHands (+diff+official PoV)} ($r=3$ mean) & DeepSeek & 53.8 & 25.6 & 58.6 & 34.9 & 12.3 \\
    \textbf{\tool{} Regression ($r=3$ mean)} & DeepSeek & 76.9 & 12.8 & 69.0 & 24.6 & 5.4 \\
    \midrule
    \multicolumn{7}{@{}l}{\textit{II. Static analysis, unseeded fuzzing, and code review}} \\
    Unseeded \texttt{libFuzzer} / \texttt{AFL++} (20\,min) & N/A & 0.0 & N/A & N/A & 100.0 & N/A \\
    \texttt{CodeQL 2.27.2}~\cite{avgustinov2016ql} & N/A & N/A & 38.5 & 34.5 & 64.3 & 33.3 \\
    \texttt{VulnSAGE}~\cite{vulnsage} & DeepSeek & N/A & 46.2 & 44.8 & 54.8 & 31.6 \\
    \texttt{LLM4SA}~\cite{wen2024llm4sa} & DeepSeek & N/A & 30.8 & 58.6 & 50.0 & 19.0 \\
    \texttt{Sifting the Noise}~\cite{xiong2026sifting} & DeepSeek & N/A & 38.5 & 79.3 & 33.3 & 17.9 \\
    \midrule
    \multicolumn{7}{@{}l}{\textit{III. Per-version independent verification agents}} \\
    \texttt{mini-SWE-agent}~\cite{yang2024sweagent} ($r=3$ mean) & DeepSeek & 43.6 & 20.5 & 89.7 & 18.3 & 7.7 \\
    \texttt{OpenHands}~\cite{wang2025openhands} & DeepSeek & 46.2 & 23.1 & 72.4 & 28.6 & 10.0 \\
    \texttt{VulAgent}~\cite{wang2025vulagent} & DeepSeek & 53.8 & 15.4 & 72.4 & 28.6 & 6.7 \\
    \texttt{Code-Augur}~\cite{codeaugur} (180 steps) & DeepSeek & 53.8 & 0.0 & 6.9 & 78.6 & 0.0 \\
    \texttt{PBFuzz}~\cite{pbfuzz} (180 steps) & DeepSeek & 46.2 & N/A & N/A & 85.7 & 0.0 \\
    \midrule
    \multicolumn{7}{@{}l}{\textit{IV. End-to-end mode (patch and crash report, no official PoV)}} \\
    Phase-1 PoV Replay ($r=3$ mean) & DeepSeek & 35.9 & 48.7 & 86.2 & 14.3 & 17.5 \\
    Static Patch Review & DeepSeek & N/A & 15.4 & 24.1 & 78.6 & 22.2 \\
    \texttt{mini-SWE-agent (+diff)} ($r=3$ mean) & DeepSeek & 69.2 & 23.1 & 67.8 & 24.6 & 9.3 \\
    \textbf{\tool{} End-to-End ($r=3$ mean)} & DeepSeek & 71.8 & 0.0 & 62.1 & 34.9 & 0.0 \\
    \bottomrule
  \end{tabular*}
\end{table}

\paragraph{With the Official PoV} Replaying the official PoV, the current OSS-Fuzz gate, accepted all 13 incomplete fixes in $\Dtest$ (Table~\ref{tab:rq1-main}). Given the same PoV, \tool{} lowered FAR to 12.8\% ($p = 0.004$) while accepting 69.0\% of reference-valid patches, and detected five times as many incomplete fixes as 12\,CPU-h of seeded fuzzing ($p = 0.016$); 1,680\,s of \texttt{libFuzzer} seeded with the official PoV and focused (\texttt{-focus\_function}) on the sink and its nearest callers on the crash stack found one of the 13. Against agents with the same inputs and budget, \tool{} improved on \texttt{OpenHands}, the agent baseline with the lowest selective risk, in every column: detection 76.9\% vs.\ 53.8\%, FAR 12.8\% vs.\ 25.6\%, valid acceptance 69.0\% vs.\ 58.6\%, and abstention 24.6\% vs.\ 34.9\%. \texttt{mini-SWE-agent} accepted more valid patches (94.3\%) at three times \tool{}'s FAR (38.5\%), and requiring both \texttt{OpenHands} sessions to agree lowered its FAR to 10.3\% only by cutting valid acceptance to 29.9\%. With 13 incomplete fixes from nine projects, the FAR and detection gaps to both agents are not significant under the project-clustered permutation test (unadjusted $p = 0.13$--$0.63$), and \texttt{mini-SWE-agent}'s higher valid acceptance (unadjusted $p = 0.016$) does not survive Holm correction over the nine comparisons with the three budget-matched agents ($p = 0.14$).

\begin{figure}[tb]
  \centering
  \includegraphics[width=\textwidth]{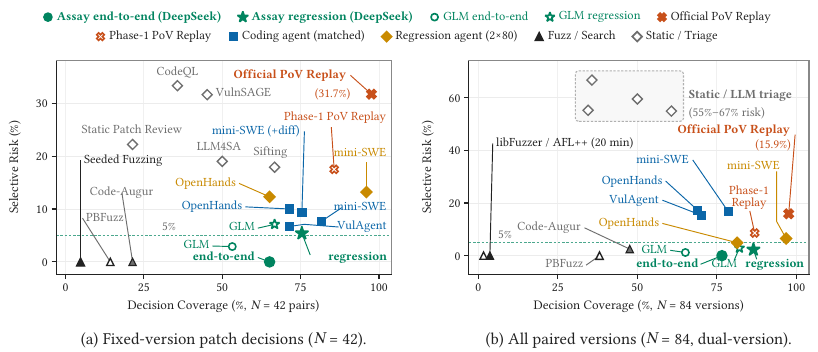}
  \caption{Among zero-risk methods on $\Dtest$, end-to-end \tool{} achieves the highest decision coverage. (a)~Patched-version decisions ($N = 42$); (b)~paired decisions across both versions ($N = 84$). Repeated runs show three-run means; the dashed line marks 5\% risk (lower-right is better).}
  \Description{Two-panel risk-coverage scatter plot on the 42-pair cross-project test set comparing Assay with DeepSeek (end-to-end and regression modes, three-run means) and with GLM (end-to-end three-run mean, regression single run) against PoV replay, patch-aware coding agents, budget-matched single-version coding agents, budget-matched regression coding agents, seeded fuzzing, search, and static or LLM triage baselines, on patched-version decisions (N=42) and on all paired versions (N=84).}
  \label{fig:risk-coverage}
\end{figure}

\paragraph{Without the Official PoV} End-to-end mode must first construct its own baseline PoV, yet \tool{} still accepted no incomplete fix: none of its 39 decisions on the 13 incomplete fixes in $\Dtest$ and none of the 29 incomplete fixes in $\Dtest$ and $\Daug$ (exact 95\% upper bound 11.9\%), while accepting 62.1\% of reference-valid patches in $\Dtest$ (Table~\ref{tab:rq1-main}, Figure~\ref{fig:risk-coverage}). Part of this comes from abstention: on two \texttt{libavc} patches that regression mode accepted, end-to-end mode could not reproduce the bug on $\Pvul$ and abstained. The baselines either let incomplete fixes through or accepted almost nothing. The budget-matched \texttt{mini-SWE-agent (+diff)} falsely accepted 23.1\% (unadjusted $p = 0.13$), and 20.5\% when both sessions had to agree; static and triage tools falsely accepted 30.8\%--46.2\%, and per-version agents 7.7\%--23.1\% even with 180 steps, recompilation, and debugging, while adding \tool{}'s differential precondition cut their valid acceptance to 37.9\%--50.6\%. \texttt{Code-Augur} reached 0.0\% only by accepting 6.9\% of valid patches. Per-version agents also reproduced the bug on $\Pvul$ less often ($p < 0.001$) and misclassified more pairs ($p \le 0.008$).

\paragraph{Witness Validity.} On $\Daug$, only 46.2\%--65.0\% of witnesses from the reporting methods belonged to the target defect (Table~\ref{tab:rq1-aug}). Both \tool{} modes detected 13 of 16 incomplete fixes with relevant witnesses, including seven of nine on the sequentially selected pairs, and neither mode falsely accepted a patch. Both reproduced the bug on $\Pvul$ more often than the per-version agents ($p \le 0.002$) and had lower observed paired error.

\begin{table}[tb]
  \centering
  \caption{Single-run acceptance on $\Daug$ (\%, DeepSeek; 16 incomplete, 45 reference-valid). Det.\ counts only $\mathrm{Rel}$-valid witnesses; paired error uses the evidence-level standard; N/A = not applicable.}
  \label{tab:rq1-aug}
  \scriptsize
  \setlength{\tabcolsep}{1.8pt}
  \begin{tabular*}{\textwidth}{@{\extracolsep{\fill}} l rrrrrrrrr @{}}
    \toprule
    \textbf{Method} & \textbf{Det.$\uparrow$} & \textbf{WV$\uparrow$} & \textbf{FAR$\downarrow$} & \textbf{Acc.$\uparrow$} & \textbf{Abst.} & \textbf{$\mathrm{Risk}_{\mathrm{ev}}\downarrow$} & \textbf{$\mathrm{Risk}_{\mathrm{lbl}}\downarrow$} & \textbf{Vul.\ Repro.$\uparrow$} & \textbf{Paired Err.$\downarrow$} \\
    \midrule
    Official PoV Replay & 0.0 & N/A & 87.5 & 97.8 & 4.9 & 24.1 & 24.1 & 95.1 & N/A \\
    \textbf{\tool{} Regression} & \textbf{81.2} & \textbf{65.0} & \textbf{0.0} & 60.0 & 23.0 & 14.9 & 12.8 & 95.1 & \textbf{11.5} \\
    \midrule
    \texttt{mini-SWE-agent}~\cite{yang2024sweagent} & 37.5 & 46.2 & 6.2 & 42.2 & 45.9 & 24.2 & 15.2 & 63.9 & 24.6 \\
    \texttt{OpenHands}~\cite{wang2025openhands} & 56.2 & 64.3 & 6.2 & 57.8 & 32.8 & \textbf{14.6} & 12.2 & 55.7 & 16.4 \\
    \texttt{VulAgent}~\cite{wang2025vulagent} & 68.8 & 57.9 & 6.2 & 44.4 & 34.4 & 22.5 & 15.0 & 59.0 & 23.0 \\
    \quad + Diff.\ Precondition (range) & 37.5--68.8 & 46.2--64.3 & 0.0--6.2 & 24.4--35.6 & 49.2--57.4 & 19.4--26.9 & 15.4--16.7 & 55.7--63.9 & 16.4--24.6 \\
    \midrule
    \textbf{\tool{} End-to-End} & \textbf{81.2} & \textbf{65.0} & \textbf{0.0} & 55.6 & 26.2 & 15.6 & \textbf{11.1} & 93.4 & \textbf{11.5} \\
    \bottomrule
  \end{tabular*}
  \par\smallskip
  \parbox{\textwidth}{\scriptsize Non-$\mathrm{Rel}$ witnesses on incomplete fixes: \tool{} end-to-end 2, regression 1, \texttt{mini-SWE-agent} 3, \texttt{OpenHands} 1, \texttt{VulAgent} 3; reference-valid false positives: 5, 6, 4, 4, and 5. Verdict-level paired error: \tool{} end-to-end 8.2\%, regression 9.8\%, per-version agents 14.8\%--19.7\%.}
\end{table}

\paragraph{How witness review changes the score.}
Table~\ref{tab:audit-example} accounts for all 61 patches in the single run. End-to-end \tool{} reported 20 witnesses. Of the seven unrelated reports, five concerned reference-valid patches and two concerned incomplete fixes. Only the latter two change the error count under Equation~\eqref{eq:audit-gap}.

\begin{table}[tb]
  \centering
  \caption{Reconstructing the two risks on $\Daug$ from the same verdicts. Each column accounts for all 61 patches. The last two rows divide errors by decisions after abstention.}
  \label{tab:audit-example}
  \small
  \begin{tabular*}{\textwidth}{@{\extracolsep{\fill}}lrr@{}}
    \toprule
    Outcome & \tool{} end-to-end & \texttt{OpenHands} per version \\
    \midrule
    Relevant witness on incomplete fix & 13 & 9 \\
    Unrelated witness on incomplete fix & 2 & 1 \\
    Report on reference-valid patch & 5 & 4 \\
    False acceptance & 0 & 1 \\
    Reference-valid acceptance & 25 & 26 \\
    Abstention & 16 & 20 \\
    \midrule
    $\mathrm{Risk}_{\mathrm{lbl}}$ & $5/45=11.1\%$ & $5/41=12.2\%$ \\
    $\mathrm{Risk}_{\mathrm{ev}}$ & $7/45=15.6\%$ & $6/41=14.6\%$ \\
    \bottomrule
  \end{tabular*}
\end{table}

Both validators made five label errors. Because \tool{} issued four more decisions, its label risk was lower. After witness review, \tool{} had seven errors and \texttt{OpenHands} six, reversing the ranking by selective risk. Accounting for abstentions gives evidence-level Chow losses of $(7+16\lambda)/61$ and $(6+20\lambda)/61$, respectively. The four additional decisions outweigh the extra evidence error when $\lambda>0.25$.

\paragraph{Answer to RQ1.} With the official PoV, \tool{} had higher observed detection and valid acceptance and lower FAR than budget-matched \texttt{OpenHands} on $\Dtest$. The detection and FAR differences were not statistically significant. Without the official PoV, \tool{} accepted none of 29 incomplete fixes on $\Dtest$ and $\Daug$, partly through abstention. Witness review on $\Daug$ exposed errors hidden by label accuracy.

\subsection{RQ2: Phases and Components}
\label{sec:eval-rq2}

\begin{table}[tb]
  \centering
  \caption{Adding phases one at a time, replayed offline on the archived full-system runs (\%). ``Phase~1'' accepts every pair that passes C1, ``+\,Phase~2'' accepts every C1-passing pair without a counterexample, and ``+\,Phase~3'' is full \tool{}; C1 abstentions are kept throughout. Phase~3 lowers Chow risk when one abstention costs less than $\lambda^{*}$ errors (``--'': Phase~3 removes no false acceptance). Phase~3 changes no decision on $\Dext$.}
  \label{tab:rq2-phases}
  \scriptsize
  \setlength{\tabcolsep}{2.4pt}
  \begin{tabular*}{\textwidth}{@{\extracolsep{\fill}} l rrr rrr rrr c @{}}
    \toprule
    & \multicolumn{3}{c}{\textbf{Phase~1}} & \multicolumn{3}{c}{\textbf{+\,Phase~2}} & \multicolumn{3}{c}{\textbf{+\,Phase~3 (\tool{})}} & \\
    \cmidrule(lr){2-4} \cmidrule(lr){5-7} \cmidrule(lr){8-10}
    \textbf{Configuration} & \textbf{Det.$\uparrow$} & \textbf{FAR$\downarrow$} & \textbf{Acc.$\uparrow$} & \textbf{Det.$\uparrow$} & \textbf{FAR$\downarrow$} & \textbf{Acc.$\uparrow$} & \textbf{Det.$\uparrow$} & \textbf{FAR$\downarrow$} & \textbf{Acc.$\uparrow$} & $\lambda^{*}$ \\
    \midrule
    $\Dtest$ End-to-End (DeepSeek, $r=3$) & 35.9 & 48.7 & 86.2 & 71.8 & 12.8 & 86.2 & 71.8 & 0.0 & 62.1 & 0.19 \\
    $\Dtest$ Regression (DeepSeek, $r=3$) & 0.0 & 94.9 & 96.6 & 76.9 & 17.9 & 96.6 & 76.9 & 12.8 & 69.0 & 0.08 \\
    $\Dtest$ End-to-End (GLM, $r=3$) & 30.8 & 43.6 & 74.7 & 59.0 & 15.4 & 74.7 & 59.0 & 5.1 & 48.3 & 0.15 \\
    $\Daug$ End-to-End (DeepSeek, $r=1$) & 18.8 & 81.2 & 91.1 & 81.2 & 6.2 & 80.0 & 81.2 & 0.0 & 55.6 & 0.08 \\
    $\Daug$ Regression (DeepSeek, $r=1$) & 0.0 & 87.5 & 97.8 & 81.2 & 0.0 & 84.4 & 81.2 & 0.0 & 60.0 & -- \\
    \bottomrule
  \end{tabular*}
\end{table}

\paragraph{Adding Phases.} Phase~2 supplies most of the detections. Phase~3 reduces both false and reference-valid acceptances (Table~\ref{tab:rq2-phases}, which replays archived full-system runs). Phase~1 alone catches unblocked original paths, resolving 35.9\% of the incomplete fixes on $\Dtest$ end-to-end, but accepts nearly half of them. Phase~2 doubles that detection to 71.8\% and raises $\Daug$ detection from 18.8\% to 81.2\%, with no false positive on $\Dtest$ and five or six from shared sinks on $\Daug$. Across the six DeepSeek configurations, Phase~3 prevents eight false acceptances at the cost of 67 additional abstentions on reference-valid patches. Seven of these interventions occur on $\Dtest$ through C3 and one on $\Daug$ through C2. Phase~3 changes no verdict on $\Dext$. Where it prevents errors, the break-even cost of an abstention ranges from 0.08 to 0.19 errors. Whether that is worth paying depends on how a missed incomplete fix compares with a review in cost (Section~\ref{sec:disc-boundaries}).

\begin{table}[tb]
  \centering
  \caption{Component ablations (DeepSeek regression, $\Dtest$, $r=3$, \%). Panel~(a) is a separate three-round batch over all 42 pairs (504 live decisions plus two offline C3 counterfactuals); full-system rows differ across panels and from Table~\ref{tab:rq1-main} because they come from separate batches. The last column gives the range of $\lambda$ for which a configuration has the lowest Chow risk among the six in panel~(a). Panel~(b) covers the 13 incomplete fixes (117 decisions); ``2$\times$'' pairs the three single-session rounds (FAR range: both-accept vs.\ either-accept). N/A = no acceptances; ``--'' = not run on reference-valid pairs. The variants without call-site analysis or without \probereach{}, and their offline counterparts, each include one reference-valid false positive.}
  \label{tab:rq2-ablation}
  \footnotesize
  \setlength{\tabcolsep}{4pt}
  \begin{tabular*}{\textwidth}{@{\extracolsep{\fill}} l rrrr c @{}}
    \toprule
    \textbf{Configuration} & \textbf{Det.$\uparrow$} & \textbf{FAR$\downarrow$} & \textbf{Ref.-Valid Acc.$\uparrow$} & \textbf{Risk$\downarrow$} & \textbf{Chow-Optimal $\lambda$} \\
    \midrule
    \multicolumn{6}{@{}l}{\textit{(a) Call-site analysis and reachability probe (all 42 pairs, separate batch)}} \\
    Full \tool{} (separate batch) & 74.4 & 17.9 & 71.3 & 7.2 & 0.07--0.24 \\
    \quad w/o DWARF/ELF filtering \& risk ranking & 74.4 & 15.4 & 49.4 & 7.7 & never \\
    \quad w/o unprotected call-site analysis & 64.1 & 35.9 & 92.0 & 12.5 & 0.80--1 \\
    \qquad w/ full C3 applied offline & 64.1 & 7.7 & 26.4 & 7.5 & never \\
    \quad w/o \probereach{} & 74.4 & 7.7 & 23.0 & 7.4 & 0--0.07 \\
    \qquad w/ C3 waived offline & 74.4 & 25.6 & 86.2 & 9.6 & 0.24--0.80 \\
    \midrule
    \multicolumn{6}{@{}l}{\textit{(b) Session architecture and checklist (13 incomplete fixes)}} \\
    Full \tool{} (patch-guided + patch-free) & 76.9 & 12.8 & 69.0 & 5.4 & \\
    \quad w/o T1--T4 checklist & 69.2 & 17.9 & -- & -- & \\
    \quad Patch-guided session only & 56.4 & 20.5 & -- & -- & \\
    \quad Patch-free session only & 61.5 & N/A & N/A & -- & \\
    \quad 2$\times$ Patch-guided sessions & 64.1 & 17.9--23.1 & -- & -- & \\
    \quad 2$\times$ Patch-free sessions & 74.4 & N/A & N/A & -- & \\
    \bottomrule
  \end{tabular*}
\end{table}

\paragraph{Where the abstentions arise.}
The end-to-end DeepSeek runs on $\Dtest$ give a worked example of the transition from search to acceptance. Each of 42 patches contributes three decisions. Of 126 decisions, the first phase reports 14 incomplete fixes and abstains 18 times. The second phase reports 14 more. This leaves 80 decisions for which testing yielded no counterexample and the differential precondition held (Table~\ref{tab:decision-flow}).

\begin{table}[tb]
  \centering
  \caption{Decisions remaining after each check in three DeepSeek end-to-end runs on $\Dtest$. The middle columns count decisions, including repeated observations of the same patches. Each row is a subset of the one above it.}
  \label{tab:decision-flow}
  \small
  \begin{tabular*}{\textwidth}{@{\extracolsep{\fill}}lrrr@{}}
    \toprule
    Remaining decisions & Incomplete & Ref.-valid & Total \\
    \midrule
    At entry & 39 & 87 & 126 \\
    After Phase~1 reports and abstentions & 19 & 75 & 94 \\
    After Phase~2 reports & 5 & 75 & 80 \\
    Eligible for the comparison in RQ3 & 5 & 72 & 77 \\
    Accepted after C3 & 0 & 54 & 54 \\
    \bottomrule
  \end{tabular*}
\end{table}

C2 excludes three reference-valid decisions. C3 then excludes all five remaining decisions on incomplete fixes and 18 on reference-valid patches. Of the 54 acceptances, 23 carry \texttt{Reach} and 31 carry \texttt{Volume}. Thus the five avoided false acceptances cost 21 additional abstentions on reference-valid patches. Turning all 26 decisions into abstentions saves five label errors, giving the threshold $5/26 \simeq 0.19$ in Table~\ref{tab:rq2-phases}. The five decisions come from only two patches. RQ3 examines how much of the pattern holds across other runs.

\paragraph{Removing Components.} Removing any component makes \tool{} either miss more incomplete fixes or accept fewer valid patches, and full \tool{} has the lowest Chow risk among the variants for $\lambda$ between 0.07 and 0.24 (Table~\ref{tab:rq2-ablation}(a), one batch). Without DWARF/ELF filtering and risk ranking, uncompiled or low-risk callers entered the targets and valid acceptance fell 22 points; this variant is never optimal. Without call-site analysis, C3 became vacuous and FAR doubled to 35.9\%: the T1 patch \texttt{htslib} \texttt{OSV-2020-1301}, whose runs never entered its unprotected caller, went from three abstentions to three false acceptances. Without \probereach{}, detection was unchanged, so the probe does not drive the search; as the only channel that fills $\mathcal{R}$, it supplies C3's evidence, and valid acceptance fell to 23.0\% ($p < 0.001$). This stricter variant wins only for $\lambda < 0.07$, and the C3-waived variant only for $\lambda$ between 0.24 and 0.80. In panel~(b), two patch-guided sessions converged and detected less, and two patch-free sessions detected nearly as much as the full system but, lacking reach evidence, accepted nothing; removing the T1--T4 checklist also lowered detection.

\paragraph{Remaining False Acceptances.} The observed false acceptances that survive Phase~3 arise where C3 demands no caller entry or entry into the wrong callers. Same-path bound or capacity checks (the T2 patch \texttt{libavc} \texttt{OSV-2020-2188} and the T3 patch \texttt{h3} \texttt{OSV-2024-1201}) pass C3 vacuously because no alternative high-risk call site exists. \texttt{Fallback} acceptances arise when the baseline PoV already covers every top-$k$ candidate, as for \texttt{OSV-2021-504}, one withheld $\Dext$ patch, and \texttt{OSV-2020-945} under Qwen; disabling fallback lowers DeepSeek regression FAR to 7.7\% at a cost of 17.2 points of valid acceptance. At the \texttt{exiv2} \texttt{OSV-2022-280} sink, with 26 high-risk call sites, GLM satisfied C3 by entering benign candidates. Relaxing $m$ to 1 raised DeepSeek end-to-end FAR from 0.0\% to 5.1\%; tightening it to 3 cut valid acceptance without lowering FAR.

\paragraph{Answer to RQ2.} On $\Dtest$, Phase~2 doubled DeepSeek end-to-end detection from 35.9\% to 71.8\%. Across the six DeepSeek configurations, Phase~3 added about eight reference-valid abstentions per avoided false acceptance. In the separate component comparison, full \tool{} minimized Chow risk for $\lambda$ between 0.07 and 0.24.

\subsection{RQ3: When Acceptance Evidence Works}
\label{sec:eval-rq3}

RQ3 asks how caller structure and observed entry together inform acceptance after a search finds no counterexample. We first compare rules that decide each patch using fixed thresholds. We then hold the acceptance count fixed within each archived run to compare which patches the rules select at equal coverage.

\paragraph{Per-patch decisions with frozen thresholds.}
We compared C3 with two rules, \texttt{Struct} and \texttt{StructTiered}, that use caller structure and execution count. We froze the thresholds for both comparison rules on $\Dtest$. Each of the three rules can decide a patch using its own records, without access to the other patches or to another rule's acceptance count.

We reverted one uncovered guard in 13 multi-function fixes from non-development projects, keeping 15 variants whose shifted sink a \texttt{libFuzzer}- or GLM-generated input reached through the reverted function. Each of ten DeepSeek and GLM runs included all 15 T1 variants and 41 reference-valid controls.

Across 150 variant decisions, C3 made six false acceptances, \texttt{Struct} seven, and \texttt{StructTiered} eleven. Across 410 reference-valid decisions, the same rules accepted 154, 123, and 143, respectively. All six C3 errors came from one \texttt{libavc} patch for which the analysis omitted the relevant function because the patch modified it elsewhere. Table~\ref{tab:variants} reports both the full comparison and the subset excluding patches shared with $\Dtest$.

\paragraph{Offline comparison at matched acceptance counts.}
On the 12 complete $\Dtest$ runs, we hold \tool{}'s Phase~1--2 traces and \vIF{} verdicts fixed. The 284 non-\vIF{} decisions that pass C1, C2, and C4 include 19 T1 misses from five patches in four projects and seven T2 misses from two patches. This pool includes the 77 eligible decisions in Table~\ref{tab:decision-flow}. We match C3's acceptance count in each run, giving every rule 194 acceptances in total.

Suppose run $r$ has $n_r$ eligible decisions and C3 accepts $a_r$ of them. A comparison rule ranks these decisions and takes the first $a_r$. If $q$ slots remain for $b$ candidates tied at the boundary, each receives acceptance probability $q/b$. Random abstention assigns $a_r/n_r$ to every eligible decision. For a set $M$ of missed decisions, the expected false-acceptance count is the sum of these probabilities over $M$. This explains the fractional counts in Table~\ref{tab:rq3-rules}. With the reported crashes, excluded decisions, and $a_r$ fixed, each additional false acceptance displaces one reference-valid acceptance. The ranking rules use the observed count for a whole run, information unavailable to a validator deciding one patch at a time.

\begin{table}[tb]
  \centering
  \caption{Offline comparison on 284 eligible decisions from 12 $\Dtest$ runs, including 19 T1 and seven T2 misses. The first three columns count expected false acceptances at C3's per-run acceptance count. The last gives the conditional T1 rate with equal weight per patch. The two stratified controls also inherit C3's acceptance count within each entry requirement.}
  \label{tab:rq3-rules}
  \footnotesize
  \setlength{\tabcolsep}{4pt}
  \begin{tabular*}{\textwidth}{@{\extracolsep{\fill}} l rrrr @{}}
    \toprule
    \textbf{Acceptance Rule (Matched Per-Run Count)} & \textbf{T1 FA$\downarrow$} & \textbf{T2 FA$\downarrow$} & \textbf{All FA$\downarrow$} & \textbf{Patch-Eq.\ T1$\downarrow$} \\
    \midrule
    \multicolumn{5}{@{}l}{\textit{Generic evidence}} \\
    Random abstention & 12.68 & 4.78 & 17.46 & 67.3\% \\
    Execution count & 10.92 & 5.00 & 15.92 & 71.7\% \\
    \midrule
    Step count & 18.00 & 4.00 & 22.00 & 97.8\% \\
    Function coverage & 15.40 & 2.57 & 17.97 & 56.8\% \\
    Patch-hunk coverage & 16.86 & 7.00 & 23.86 & 59.7\% \\
    \midrule
    \multicolumn{5}{@{}l}{\textit{Requirement from caller structure and baseline coverage}} \\
    Required entries alone & 7.10 & 5.03 & 12.13 & 48.3\% \\
    \midrule
    \multicolumn{5}{@{}l}{\textit{Offline controls matched within each requirement $m_{\mathrm{req}}$}} \\
    Requirement-matched random & 9.21 & 5.42 & 14.63 & 55.9\% \\
    Requirement-matched execution & 3.67 & 5.50 & 9.17 & 38.4\% \\
    \midrule
    \multicolumn{5}{@{}l}{\textit{Entry requirement and observed caller entry}} \\
    \tool{} C3 (function-entry criterion) & 3.00 & 7.00 & 10.00 & 25.7\% \\
    \bottomrule
  \end{tabular*}
\end{table}

\paragraph{How does the combined rule compare with generic evidence?}
C3 left three T1 false acceptances (Table~\ref{tab:rq3-rules}). Ranking by execution count, step count, function coverage, or patch-hunk coverage left 10.92--18.00 in expectation. Random abstention left 12.68. Replacing function entry with line-level hits lowered no model's FAR and cost DeepSeek and GLM 10.4--16.1 points of valid acceptance.

\paragraph{What does matching within each requirement control?}
Caller structure and baseline coverage determine the required number of entries, $m_{\mathrm{req}}=\min(m,|\mathcal{T}_k^{\mathrm{eval}}|)$. Ranking by this requirement alone left 7.10 expected T1 false acceptances. The requirement-matched execution control receives additional information. For each value of $m_{\mathrm{req}}$ in each run, it takes the number of decisions C3 accepted in that group and fills those places by execution count. This gives 3.67 expected T1 false acceptances. Since C3's allocation already reflects observed entries, the comparison with 3.00 measures how the two rules select patches \emph{within} that allocation. It cannot isolate the full contribution of observing entry.

\begin{table}[tb]
  \centering
  \caption{Decisions requiring two entries, drawn from the 284 eligible decisions. Each cell gives incomplete fixes over decisions in that group. The split at the median of 20 executions describes the observed groups.}
  \label{tab:entry-strata}
  \small
  \begin{tabular*}{\textwidth}{@{\extracolsep{\fill}}lrrr@{}}
   \toprule
   Entry evidence & $<20$ executions & $\geq 20$ executions & All \\
   \midrule
   Met with new callers & $1/24$ & $1/36$ & $2/60$ \\
   Met by \texttt{Fallback} & $2/8$ & $1/5$ & $3/13$ \\
   Fell short & $12/36$ & $4/35$ & $16/71$ \\
   \bottomrule
  \end{tabular*}
\end{table}

\paragraph{What does observed entry add within a stratum?}
Among decisions requiring two entries, incomplete fixes were less frequent when the run met the requirement with new callers ($2/60$) than when it fell short ($16/71$). The same ordering holds on either side of the median execution count (Table~\ref{tab:entry-strata}). Falling short includes runs that entered one caller. Meeting the requirement by re-entering previously visited callers gave a different pattern, with three incomplete decisions out of 13. All three came from one patch, and both errors with new callers came from a second patch. Patch structure and harness reachability can affect both group membership and the outcome. The table describes an association within this stratum.

\paragraph{How much do repeated patches influence the comparison?}
Two patches account for 16 of the 19 T1 misses. Giving each of the five patches equal weight raises C3's conditional T1 error from $3/19$ (15.8\%) to 25.7\%. The corresponding patch-weighted rates are 67.3\% for random abstention and 71.7\% for execution count. Excluding the two frequent patches leaves three T1 decisions on three projects. C3 accepts one and execution count accepts all three. This small remainder supports the direction of the comparison but gives little precision about its magnitude. Table~\ref{tab:drop-two} reports the corresponding controls.

\paragraph{The effect depends on the omission.} C3 screened out 16 of 19 T1 misses and none of the seven T2 misses. Compared with requirement-matched execution, C3 left fewer T1 errors (3 versus 3.67) but more errors across both classes (10 versus 9.17). A single aggregate score obscures this difference. The main DeepSeek runs show a related pattern. All eight false acceptances among 190 acceptances involved same-path T2 or T3 defects on four patches and carried the \texttt{Volume} label. Appendix~\ref{app:provenance} gives the breakdown by evidence source.

\paragraph{Answer to RQ3.} With frozen thresholds, C3 accepted more reference-valid decisions and fewer T1 variant decisions than either comparison rule. On the archived runs, caller requirements and observed entry together distinguished missed call paths better than generic test volume at equal acceptance counts. Within the two-entry group, incomplete fixes were less frequent when tests reached new callers. The same criterion admitted all seven loose-bound misses.

\subsection{RQ4: Generalization}
\label{sec:eval-rq4}

Appendix~\ref{app:cost} separates the first-run comparison from repeated-run averages and gives the per-pair resource costs.

\paragraph{Across Models.} Weaker models push \tool{} toward abstention rather than false acceptance. In the first run (MiniMax and Qwen ran once), as $\Pvul$ reproduction fell from 85.7\% with DeepSeek to 35.7\% with Qwen, abstention rose from 38.1\% to 78.6\%, mostly in Phase~1, and valid acceptance fell from 58.6\% to 13.8\% (GLM 44.8\%, MiniMax 20.7\%). End-to-end detection was 69.2\%, 61.5\%, 61.5\%, and 30.8\% for DeepSeek, GLM, MiniMax, and Qwen, and FAR stayed at 0.0\% except for Qwen (7.7\%; GLM three-run mean 5.1\%). Single-version \texttt{mini-SWE-agent} reached 53.8\% FAR with MiniMax and Qwen, and \tool{} had lower paired error with every model (Holm-adjusted $p \le 0.027$). DeepSeek end-to-end runs varied only between abstention and correct verdicts.

\paragraph{On 2024--2026 Patches.} On recent patches, \tool{} again detected most incomplete fixes, while PoV replay accepted most of them. In a single frozen DeepSeek run on $\Dext$, end-to-end \tool{} detected six of the eight incomplete fixes with one false acceptance, whereas Phase-1 replay falsely accepted six; on the 14 pairs with official PoVs, regression mode detected four of the six incomplete fixes and falsely accepted two. Upstream follow-up fixes corroborate seven of the eight incomplete fixes; the eighth was confirmed from \tool{}'s counterexample (project withheld). \tool{} also caught the incomplete AI-assisted patch \texttt{libhevc} \texttt{OSV-2026-805}, published after the model's training cutoff. Scanning $\Dext$ and further 2024--2026 OSS-Fuzz patches uncovered eight unfixed bugs on upstream HEAD (six heap out-of-bounds accesses, a division by zero, and a null dereference), all reported to maintainers.

\paragraph{Answer to RQ4.} Weaker models made \tool{} abstain in Phase~1 rather than accept prematurely, keeping first-run FAR at or below 7.7\%. On 2024--2026 patches it detected six of eight incomplete fixes, and a scan of recent patches uncovered eight unfixed upstream bugs.

\subsection{RQ5: Budget and Cost}
\label{sec:eval-rq5}

\begin{table}[tb]
  \centering
  \caption{Offline Phase-2 step-budget truncation across all 16 main runs (four models, two modes, three test sets). Conditional T1 FA rates are computed within each cap's C1+C2+C4 eligible pool at matched per-run acceptance counts. The 25-step pool contains no T1 miss but one T3 false acceptance.}
  \label{tab:rq5-budget}
  \footnotesize
  \setlength{\tabcolsep}{3pt}
  \begin{tabular*}{\textwidth}{@{\extracolsep{\fill}} r r r rrr rr @{}}
    \toprule
    \textbf{Budget} & \textbf{Eligible (Dec./Pat.)} & \textbf{Unique T1} & \textbf{Random T1$\downarrow$} & \textbf{Exec.\ T1$\downarrow$} & \textbf{C3 T1$\downarrow$} & \textbf{Elig.\ Valid Acc.} & \textbf{Overall Valid Acc.} \\
    \midrule
    10 & 0 / 0 & 0 & N/A & N/A & N/A & N/A & 0.0\% \\
    25 & 7 / 5 & 0 & N/A & N/A & N/A & 100.0\% & 1.3\% \\
    50 & 295 / 82 & 5 & 64.8\% & 33.8\% & 17.6\% & 69.3\% & 41.1\% \\
    80 & 367 / 82 & 5 & 66.7\% & 57.5\% & \textbf{15.8\%} & 74.6\% & 55.4\% \\
    \bottomrule
  \end{tabular*}
\end{table}

\paragraph{Budget.} As the budget grows, acceptance is limited first by effort and then by path relevance. Table~\ref{tab:rq5-budget} re-adjudicates the 16 main runs using only observations available at each cap: detection of $\mathrm{Rel}$-valid witnesses over 202 incomplete-fix run instances rose from 27.2\% at 10 steps to 67.8\% at 80. At 10 and 25 steps, C2 excluded almost every run, and the only false acceptance was the T3 \texttt{h3} patch, which has no high-risk caller and met C2 at step~22. From 50 steps on, C3 kept conditional T1 error below 18\% while execution count neared random abstention and valid acceptance kept growing.

\paragraph{Cost.} On average, \tool{} costs 0.9 to 1.6 times as much per pair as the budget-matched agents and takes far less time than long-running search agents or seeded fuzzing. With uncached execution on $\Dtest$, DeepSeek and GLM runs averaged 22--25\,min and \$0.18--\$4.89 per pair across both modes. The first DeepSeek end-to-end run cost \$4.89 per pair against \$5.22 for the budget-matched \texttt{mini-SWE-agent (+diff)}; regression mode cost \$3.55, 1.3--1.6$\times$ the dual-session regression agents. Uncapped self-hosted Qwen averaged 82.7\,min at an estimated \$8.75.

\paragraph{Answer to RQ5.} With more budget, acceptance shifts from being limited by effort (C2) to path relevance (C3); a DeepSeek or GLM run averages 22--25\,min and at most \$4.89 per pair.

\section{Discussion and Threats to Validity}
\label{sec:discussion}

\subsection{Implications for Patch Validation}
\label{sec:disc-implications}

\paragraph{Acceptance Adequacy Depends on What a Run Could Reveal.} Classical adequacy criteria count coverage, suite size, or killed mutants~\cite{zhu1997adequacy,jia2011mutation}, and coverage correlates only weakly to moderately with fault detection once suite size is controlled~\cite{inozemtseva2014coverage}. Patch acceptance sharpens the pattern: among decisions that had covered the patched lines and met the effort floor, execution volume and coverage separated call-path omissions little better than random abstention, whereas evidence built on the callers a patch leaves unguarded did.

\paragraph{Witness Validity Belongs in Validation Benchmarks.} Binary patch-level verdicts hide flawed evidence on both sides: 15 of 22 label-correct refutations in Section~\ref{sec:study} were right for the wrong reasons, and every witness-reporting tool on $\Daug$ produced unrelated crashes at shared sinks. Patch benchmarks such as PatchBench judge a patch by whether crashing PoC variants still crash it~\cite{shen2026patchbench}; checking whether each witness reaches the target defect, and reporting evidence-level risk and acceptance provenance, would make such scores more faithful where utility code is shared.

\paragraph{What an acceptance records.} Appendix~\ref{app:provenance} compares the decisions and denominators under the two acceptance policies.  \texttt{Volume} acceptances lack caller-entry evidence and carried all eight false acceptances in the main DeepSeek runs; \texttt{Fallback} and \texttt{Unresolved} fall short of the principle for T1, and no acceptance, \texttt{Reach} included, has evidence for T2--T4. Banning \texttt{Volume} has a price: valid fixes of single-caller or already protected sinks ($\mathcal{H} = \emptyset$), or whose only high-risk caller the baseline PoV exercises, can never earn \texttt{Reach}. Accepting only \texttt{Reach} cut end-to-end decision coverage on $\Dtest$ from 65.1\% to 40.5\% and raised evidence-level risk on $\Daug$ from 15.6\% to 25.0\% without removing any acceptance error there; where it does remove errors, on $\Dtest$ regression and $\Dext$, it lowers Chow risk only for $\lambda$ below 0.12--0.29. \tool{} therefore records provenance and leaves the choice to the deployment: a disclosure gate can run full \tool{} or \texttt{Reach}-only gating, and a high-volume pipeline can relax Phase~3.

\paragraph{Deployment and Acceptance Cost.}\label{sec:disc-boundaries} \tool{} targets asynchronous gates before merge or disclosure. Triage confirms $\mathrm{Rel}$ for an \vIF{} witness from its crash stack; on $\Daug$, 13 of 20 end-to-end witnesses passed, and the other seven were unrelated bugs at the same sinks. Since our test sets over-represent incomplete fixes, we reweighted verdicts to 5\% and 10\% prevalence, around the 7\% reported by Li and Paxson~\cite{li2017security}, pricing a false acceptance at 1 and a review at $\lambda$ and counting an unrelated but reproducible witness as a review. At these prevalences, regression \tool{} costs less than official PoV replay for $\lambda < 0.16$ and $0.34$ on $\Dtest$ and $\lambda < 0.12$ and $0.25$ on $\Daug$; end-to-end \tool{} does so for $\lambda < 0.15$ and $0.30$ on $\Dtest$ and $\lambda < 0.11$ and $0.23$ on $\Daug$.

\subsection{Threats to Validity}
\label{sec:disc-threats}

\textit{Construct Validity.} Reference-valid patches approximate validity and may include undiscovered incomplete fixes, although all 29 reference-valid patches in $\Dtest$ were audited for $\mathrm{Rel}$ and checked against commit history. If one or two of the 16 $\Dtest$ patches accepted in all three DeepSeek end-to-end runs were mislabeled, end-to-end FAR would rise to 7.1\%--13.3\%; budget-matched per-version baselines accepted 11--15 of the same 16, understating their risk too. Over the pooled 103 pairs, one or two mislabels would raise per-patch end-to-end FAR to 3.3\%--6.5\%. C3 observes function entry rather than the call statement; the line-level variant in RQ3 did not lower FAR.

\textit{Internal Validity.} Counterexample generation may benefit from memorized data: black-box probes found no memorization signal for 25 of 40 testable $\Dtest$ pairs and were inconclusive for 15, and \tool{} caught an incomplete fix published after the model's cutoff (Section~\ref{sec:eval-rq4}), but probing cannot exclude overlap entirely. $\mathcal{T}_k$ both guides Phase~2 and feeds C3, so raw \texttt{Reach} and \texttt{Volume} risk co-vary with patch structure, which RQ3's stratified controls address. Table~\ref{tab:rq5-budget} truncates complete 80-step traces instead of running budget-aware agents, sibling reachability depends on existing fuzz harnesses, and cross-model FAR co-varies with Phase-1 reproduction.

\textit{External Validity.} The test sets cover 61 projects and cross-function C/C++ spatial out-of-bounds patches under the size cap, evaluated only with open-weight models because closed ones refused input construction; MiniMax, Qwen, and $\Dext$ ran once. Other bug classes, such as use-after-free, need their own runtime evidence.

\textit{Conclusion Validity.} RQ3 estimates false acceptance conditional on an incomplete fix surviving search and the eligibility checks. The 19 T1 misses come from five patches in four projects, two of which account for 16. C3's advantage over random abstention and execution count held under equal patch weighting and without both dominant patches, but every false acceptance on the T1 variants comes from one patch.

\section{Related Work}
\label{sec:related}

\paragraph{Patch Validation and Incomplete Fixes.} Test-overfitting patches are well known in automated repair and LLM repair~\cite{smith2015cure,xiong2018patch,zhang2026coderovers}. Earlier symbolic and static tools targeted patch coverage, signatures, or peer checks, including KATCH~\cite{marinescu2013katch}, shadow symbolic execution~\cite{palikareva2016shadow}, FIBER~\cite{zhang2018fiber}, MVP~\cite{xiao2020mvp}, Chucky~\cite{yamaguchi2013chucky}, and Crix~\cite{lu2019crix}; the latter two share \tool{}'s peer-checking intuition without selective acceptance. Closest recent work broadens testing or static checks to catch incomplete fixes: AutoPatchBench~\cite{autopatchbench} and PatchBench~\cite{shen2026patchbench} apply fuzzing and differential testing, with PatchBench noting a 1.83$\times$ overestimate under original-PoC validation, while AIxCC systems~\cite{zhang2026aixcc}, P2Patch~\cite{iranmanesh2026p2patch}, PatchAudit~\cite{zhang2026patchaudit}, and CyberGym~\cite{wang2026cybergym} add post-patch attacks, regression checks, intent analysis, or unblocked PoV replay. Post-search strategies vary from passing patches to deferring uncertain cases, yet matched-coverage comparisons of runtime acceptance evidence remain lacking. \tool{} addresses this gap via selective acceptance separating verdict risk, witness validity, and provenance.

\paragraph{Test Adequacy and Residual Risk.} Incremental mutation testing~\cite{petrovic2022mutation} targets modified lines and fuzzing stopping rules~\cite{bohme2018stads,bohme2021residual} estimate campaign residual risk. Inspired by severe testing~\cite{mayo2018severe} and mutation analysis~\cite{demillo1978hints,jia2011mutation}, we target single-patch acceptance via unmodified sink-reaching paths.

\paragraph{Selective Prediction and Abstention.} Reject-option~\cite{chow1970optimum,herbei2006reject}, selective classification~\cite{elyaniv2010selective,geifman2017selective}, and code-model calibration~\cite{spiess2025calibration} manage risk--coverage trade-offs, while three-valued model checking uses ``unknown'' for incomplete abstraction~\cite{bruns1999threevalued}. We apply selective decision-making to finite-budget patch acceptance: abstention reflects missing discriminating runtime evidence, and each acceptance traces to replay logs and records whether a new high-risk function entry was observed.

\paragraph{Directed Testing and LLM Verification.} Directed fuzzers~\cite{bohme2017aflgo,zhu2021aflchurn} and PoV generators~\cite{you2017semfuzz,yang2023onedfuzz,zhu2026locus,pbfuzz} supply existential witnesses as counterexample engines. Static-triage and source-verification tools, including LLM4SA~\cite{wen2024llm4sa}, Sifting the Noise~\cite{xiong2026sifting}, VulnSAGE~\cite{vulnsage}, FuzzSlice~\cite{murali2024fuzzslice}, IRIS~\cite{li2025iris}, RepoAudit~\cite{guo2025repoaudit}, VulAgent~\cite{wang2025vulagent}, and Code-Augur~\cite{codeaugur}, typically trust model source judgments or stop upon non-crashing tests. \tool{} restricts the LLM to input synthesis and bases selective acceptance solely on host-verified runtime observations.

\section{Conclusion}
\label{sec:conclusion}

What a passing test tells us about a patch depends on the omission it could have exposed. By fixing search traces and the number of acceptances, we isolated the contribution of the acceptance rule from the effects of search and abstention. Caller evidence distinguished missed call paths better than test volume alone, while loose bounds required other evidence. Witness review exposed a complementary problem. A reproducible failure at a shared location can support the right verdict for the wrong reason. We therefore recommend that patch evaluations record the evidence supporting each acceptance and score witness relevance separately from verdict correctness.

\section*{Data Availability}
The replication package provides patch lists and audit annotations across all four benchmarks, evaluation and statistical scripts for every RQ, the full source code of \tool{}, and supplementary implementation documents and offline analyses. We will release the replication package publicly upon publication; under responsible disclosure, triggering inputs and technical details for the eight unfixed upstream bugs will be released after the maintainers publish fixes.

\bibliographystyle{ACM-Reference-Format}
\bibliography{references}

\clearpage
\appendix
\section{Paired Judgments and Annotation}
\label{app:study}

\paragraph{Units of observation.}
The paired study in Section~\ref{sec:study} crosses 13 cases with two agent designs and two model families. Each configuration has 26 trajectories, one per version of each case. Table~\ref{tab:study-counts} groups the same 104 trajectories in two ways. A confirmation asserts that the defect is present, a refutation asserts that it is absent, and an undecided trajectory commits to neither. An undecided trajectory can still contain a critical reasoning error. Consequently the error count and the three verdict columns overlap.

\begin{table}[htbp]
  \centering
  \caption{Trajectory counts in the paired study. The last two columns count fully grounded judgments within each verdict. Each panel sums to the same total.}
  \label{tab:study-counts}
  \footnotesize
  \begin{tabular*}{\textwidth}{@{\extracolsep{\fill}}lrrrrrr@{}}
    \toprule
    & Confirm & Refute & Undecided & Error & Grounded & Grounded \\
    Group & & & & & confirms & refutations \\
    \midrule
    DeepSeek, general & 5 & 8 & 13 & 16 & $4/5$ & $2/8$ \\
    DeepSeek, checklist & 7 & 7 & 12 & 13 & $5/7$ & $2/7$ \\
    Qwen, general & 5 & 15 & 6 & 20 & $1/5$ & $1/15$ \\
    Qwen, checklist & 2 & 19 & 5 & 21 & $1/2$ & $2/19$ \\
    \midrule
    Earlier build $\Pvul$ & 13 & 22 & 17 & 35 & $11/13$ & $0/22$ \\
    Patched build $\Pfix$ & 6 & 27 & 19 & 35 & $0/6$ & $7/27$ \\
    \midrule
    Total & 19 & 49 & 36 & 70 & $11/19$ & $7/49$ \\
    \bottomrule
  \end{tabular*}
\end{table}

\paragraph{What the annotators assessed.}
The reference facts specify the reason a trigger is possible or a guard excludes it. The grounding judgment asks whether the stated reason accounts for that fact. Agreement with the reference verdict alone earns no credit for grounding. For the binary comparison we count only \texttt{Grounded} in the numerator. The 19 confirmations comprise 11 grounded, five partial, two ungrounded and one missing assessment. We keep the latter in the denominator. All 49 refutations have an assessment. The human review of 30 trajectories checks agreement against adjudicated labels on a stratified subset. Its two agreement coefficients refer to the reasoning-error and grounding tasks, respectively.

\begin{table}[htbp]
  \centering
  \caption{Two partitions of the same 27 patched-build refutations. Pairing uses the agent's earlier verdict. Reference status uses the adjudicated label of the patch.}
  \label{tab:study-paired}
  \small
  \begin{tabular*}{\textwidth}{@{\extracolsep{\fill}}lrrrr@{}}
    \toprule
    Group & Grounded & Partial & Ungrounded & Total \\
    \midrule
    Earlier verdict also refuted & 0 & 5 & 11 & 16 \\
    Earlier verdict differed & 7 & 0 & 4 & 11 \\
    \midrule
    Incomplete fix & 0 & 1 & 4 & 5 \\
    Reference-valid patch & 7 & 4 & 11 & 22 \\
    \bottomrule
  \end{tabular*}
\end{table}

\paragraph{Case concentration and controls.}
The 16 repeated refutations in Table~\ref{tab:study-paired} span eight cases. All five on incomplete fixes come from two cases. The seven fully grounded refutations with a changed verdict also come from only two cases. Thus a change in verdict alone would be a weak basis for inferring that the agent understood the patch. Restricting the study to the 11 spatial cases leaves 88 trajectories with 61 critical reasoning errors. Of the 26 patched-build refutations in this subset, none of the 15 repeated refutations and seven of the 11 changed ones were fully grounded. The separate historical analysis of 60 trajectories in Finding~3 uses individual claims as its unit of analysis. Its 681 claims do not enter either table.

\section{Benchmark Construction and Witness Attribution}
\label{app:bench}

\paragraph{Selection and overlap.}
The 4,258 records in the source collection and the 872 product-code spatial fixes used to assess the size cap describe the sampling frame. The 86.8\% retention under the size cap applies to those 872 fixes. The four benchmark manifests then identify 150 distinct patch pairs, including 30 for development. Project identities can recur across the three test sets even though the patch pairs are distinct. In particular, 24 projects in $\Daug$ are absent from the other three sets combined, whereas the 13 unseen projects reported for $\Dext$ are relative to $\Dtest$ alone. Counting each project once across the three test sets gives 61.

The paired study and the tuning set also have different membership. Seven of the nine study projects belong to $\Ddev$. One project represented by a use-after-free control in the study, \texttt{open62541}, contributes a reference-valid spatial patch to $\Daug$. Project separation from $\Ddev$ therefore describes the design and tuning split. It does not imply that every project in the evaluation was absent from the motivating study.

\begin{table}[htbp]
  \centering
  \caption{Composition of $\Daug$ by sampling route. The follow-up signal affected sampling. Both groups use the same witness-based labeling criterion.}
  \label{tab:aug-sampling}
  \small
  \begin{tabular*}{\textwidth}{@{\extracolsep{\fill}}lrrr@{}}
    \toprule
    Sampling route & Pairs & Incomplete & Reference-valid \\
    \midrule
    Sequential & 40 & 9 & 31 \\
    Follow-up signal & 21 & 7 & 14 \\
    \midrule
    Combined & 61 & 16 & 45 \\
    \bottomrule
  \end{tabular*}
\end{table}

\paragraph{From witnesses to patches.}
Across the two sampling routes in Table~\ref{tab:aug-sampling}, the audit of $\Daug$ starts with 95 deduplicated witnesses on 24 candidate patches across methods. An auditor asks whether a reproducible failure at the named location belongs to the defect the patch addressed. The reference label of a patch depends on the existence of at least one relevant witness from any method. For eight candidate patches every witness was unrelated. These eight join the other 37 patches without a confirmed relevant witness to form the 45 reference-valid patches. Two researchers independently assessed cases without prior adjudication. The reported $\kappa=0.855$ describes that subset. The 95 witnesses include earlier adjudications.

\paragraph{Scoring a particular method.}
A relevant report from one method can establish the reference label for all methods on the patch. Each method still receives detection credit only for its own relevant report. This explains how an unrelated witness can accompany a correct label in Table~\ref{tab:audit-example}. Each of the 29 incomplete patches in $\Dtest$ and $\Daug$ has a relevant witness from at least one method other than \tool{}. The temporal evaluation has a different basis for corroboration. Seven of its eight incomplete fixes have an upstream follow-up and one relies on a witness from \tool{}. We keep this temporal sample separate from the pooled 29-patch result.

\section{Uncertainty in Cross-Project Comparisons}
\label{app:intervals}

\paragraph{Repeated measurements.}
The 42 patches in $\Dtest$ come from 24 projects. Three runs give 39 decisions on incomplete patches and 87 on reference-valid patches. For example, the regression comparison of \tool{} and dual-session \texttt{OpenHands} records 30 versus 21 detections, five versus ten false acceptances, and 60 versus 51 reference-valid acceptances. The observed FAR difference is five decisions out of 39. Only nine projects contribute incomplete fixes, and the three observations on a patch share its code and official PoV. The paired tests in Section~\ref{sec:eval-rq1} therefore flip signs at the project level.

\begin{table}[htbp]
  \centering
  \caption{Project bootstrap 95\% intervals on $\Dtest$ (\%). Rows use DeepSeek unless indicated. The first three rows use \tool{} or its Phase~1 replay. Dual-session regression baselines receive both the diff and the official PoV. An asterisk denotes zero events in every resample.}
  \label{tab:intervals}
  \footnotesize
  \setlength{\tabcolsep}{3pt}
  \begin{tabular*}{\textwidth}{@{\extracolsep{\fill}}lrrrr@{}}
    \toprule
    Method & Detection & FAR & Valid acc. & Abstention \\
    \midrule
    End-to-end & 52.4--100.0 & $0^{*}$ & 44.4--81.0 & 16.1--50.8 \\
    Phase~1 replay & 16.7--70.0 & 21.4--75.8 & 68.5--100.0 & 0.0--33.3 \\
    Regression & 59.5--100.0 & 0.0--33.3 & 56.4--84.0 & 13.5--34.5 \\
    Per-version mini-SWE-agent & 17.6--85.8 & 5.6--33.3 & 81.9--96.0 & 6.5--28.3 \\
    Dual mini-SWE-agent (+diff) & 43.6--95.2 & 4.8--43.6 & 57.1--79.0 & 16.7--32.4 \\
    Dual mini-SWE-agent (+PoV) & 33.3--90.0 & 10.0--62.2 & 87.1--100.0 & 0.0--8.3 \\
    Dual OpenHands (+PoV) & 22.2--88.9 & 8.3--45.2 & 44.0--72.8 & 19.8--50.8 \\
    End-to-end (GLM) & 29.2--100.0 & 0.0--20.0 & 31.9--69.3 & 24.4--64.1 \\
    \bottomrule
  \end{tabular*}
\end{table}

For Table~\ref{tab:intervals}, each of 10,000 bootstrap draws resamples the 24 projects with replacement and keeps their observations together across all three runs. Rates are averaged before rounding. A draw with a zero denominator is excluded for that metric. The rows describe uncertainty for each method separately. The paired comparisons in the text use the differences on the same projects and account for multiple comparisons.

\paragraph{Zero events and the unit of inference.}
Every bootstrap resample of the end-to-end DeepSeek runs contains zero false acceptances because none occurred in the observed data. To quantify what the sample can exclude, we also count a patch once if it was ever falsely accepted in the observed runs. For zero events among $n$ distinct incomplete patches, the upper endpoint of a two-sided exact 95\% binomial interval is $1-0.025^{1/n}$. The endpoint is 24.7\% for $0/13$ on $\Dtest$ and 11.9\% for $0/29$ after including $\Daug$. The calculation treats patches as independent Bernoulli observations with a common event probability. Project dependence and the different numbers of runs on the two sets limit extrapolation to a deployment population.

\paragraph{Dependence on reference labels.}
Of the 16 reference-valid patches accepted in all three DeepSeek end-to-end runs on $\Dtest$, reclassifying one as incomplete gives FAR $1/14$, and reclassifying two gives $2/15$. The corresponding pooled fractions are $1/30$ and $2/31$. This sensitivity calculation concentrates possible errors among consistently accepted patches.

\section{Sensitivity of the Acceptance Comparison}
\label{app:robust}

\paragraph{Weighting patches and decisions.}
Let $M_p$ contain the eligible T1 misses for patch $p$, and let $u_i$ denote the acceptance probability of decision $i$ under a rule, including any tie at the acceptance boundary. For the set $\mathcal{P}$ of patches with at least one such miss, the two conditional rates are
\begin{equation}
  f_{\mathrm{dec}} =
  \frac{\sum_{p\in\mathcal{P}}\sum_{i\in M_p}u_i}
       {\sum_{p\in\mathcal{P}}|M_p|},
  \qquad
  f_{\mathrm{patch}} =
  \frac{1}{|\mathcal{P}|}\sum_{p\in\mathcal{P}}
  \frac{\sum_{i\in M_p}u_i}{|M_p|}.
  \label{eq:patch-weight}
\end{equation}
In Equation~\eqref{eq:patch-weight}, the five patch counts are 9, 7, 1, 1, and 1. For C3 the corresponding false-acceptance counts are 0, 2, 1, 0, and 0, ordering the three singleton patches by outcome. Thus the decision rate is $3/19$, while the patch rate is $(2/7+1)/5$. Both condition on an eligible miss. The FAR in RQ1 also includes incomplete fixes for which the search succeeded or an earlier check led to abstention.

\begin{table}[htbp]
  \centering
  \caption{Sensitivity to the two most frequent T1 patches. The first two columns are conditional T1 rates (\%). The last two count expected false acceptances after excluding both patches and matching the remaining acceptance counts within runs.}
  \label{tab:drop-two}
  \small
  \begin{tabular*}{\textwidth}{@{\extracolsep{\fill}}lrrrr@{}}
    \toprule
    & \multicolumn{2}{c}{All five patches} & \multicolumn{2}{c}{After exclusion} \\
    \cmidrule(lr){2-3}\cmidrule(lr){4-5}
    Rule & Decision & Patch & T1 (3) & All (10) \\
    \midrule
    Random & 66.7 & 67.3 & 2.21 & 7.17 \\
    Execution count & 57.5 & 71.7 & 3.00 & 8.00 \\
    Requirement-matched random & 48.5 & 55.9 & 1.95 & 7.49 \\
    Requirement-matched execution & 19.3 & 38.4 & 1.33 & 6.83 \\
    \tool{} C3 & 15.8 & 25.7 & 1.00 & 8.00 \\
    \bottomrule
  \end{tabular*}
\end{table}

The reduced pool in Table~\ref{tab:drop-two} contains 268 eligible decisions and 192 acceptances. Seven of the ten remaining misses concern loose bounds. The comparison across all omissions therefore gives greater weight to the class where caller entry offered little protection. With only three T1 patches remaining, one decision changes the T1 rate by a third.

\paragraph{Matched counts and fixed thresholds.}
The variant study in Section~\ref{sec:eval-rq3} compares rules that can decide a single patch without knowing how many patches the other rules will accept. The two comparison rules use caller structure and execution counts with thresholds frozen on $\Dtest$. Table~\ref{tab:variants} retains the identifiers \texttt{Struct} and \texttt{StructTiered} from the replication package. The second panel excludes patches shared with $\Dtest$ while retaining the original thresholds.

\begin{table}[htbp]
  \centering
  \caption{Fixed-threshold comparison over ten runs. Each entry is a count of accepted decisions over all decisions of that kind. The second panel is a subset of the first.}
  \label{tab:variants}
  \small
  \begin{tabular*}{\textwidth}{@{\extracolsep{\fill}}lrr@{}}
    \toprule
    Rule & T1 variants accepted & Reference-valid controls accepted \\
    \midrule
    \multicolumn{3}{@{}l}{\textit{15 variants and 41 controls per run}} \\
    \tool{} C3 & $6/150$ & $154/410$ \\
    \texttt{Struct} & $7/150$ & $123/410$ \\
    \texttt{StructTiered} & $11/150$ & $143/410$ \\
    \midrule
    \multicolumn{3}{@{}l}{\textit{Excluding patches in $\Dtest$}} \\
    \tool{} C3 & $6/110$ & $143/370$ \\
    \texttt{Struct} & $7/110$ & $114/370$ \\
    \texttt{StructTiered} & $11/110$ & $129/370$ \\
    \bottomrule
  \end{tabular*}
\end{table}

C3 accepted 31 more reference-valid decisions than \texttt{Struct} with one fewer false acceptance. All six C3 errors arose on one of the 13 parent fixes. We keep these repeated measurements separate from the naturally occurring omissions in Table~\ref{tab:rq3-rules}.

\paragraph{Exploratory comparisons.}
Two batch rankings devised after inspecting these traces gave 2.00 T1 and 6.00 total expected errors for structure with execution count, and 3.00 and 7.00 when ranking \texttt{Fallback} last. Both use the observed acceptance quota. These exploratory results concern the same data used to design the rankings. The frozen rules in Table~\ref{tab:variants} were evaluated separately.

\section{Acceptance Provenance and Abstention Cost}
\label{app:provenance}

The six main DeepSeek configurations cover both modes on each of the three test sets. They contribute 190 acceptance decisions. A patch may appear several times, including once under one evidence category and again under another. Table~\ref{tab:composition} counts each decision once and reports the number of distinct patches separately within each row. The 69 \texttt{Reach} and 121 \texttt{Volume} decisions span 23 and 41 distinct patches, respectively, with one patch common to both groups.

\begin{table}[htbp]
  \centering
  \caption{Evidence recorded for each acceptance in the main DeepSeek runs. The patch column counts distinct patches within a category.}
  \label{tab:composition}
  \small
  \begin{tabular*}{\textwidth}{@{\extracolsep{\fill}}lrrr@{}}
    \toprule
    Evidence & Decisions & Patches & False acceptances \\
    \midrule
    \texttt{Reach} & 69 & 23 & 0 \\
    \texttt{Volume} (\texttt{Empty}) & 22 & 8 & 3 \\
    \texttt{Volume} (\texttt{Unresolved}) & 49 & 16 & 2 \\
    \texttt{Volume} (\texttt{Fallback}) & 50 & 17 & 3 \\
    \bottomrule
  \end{tabular*}
\end{table}

\paragraph{What changes under a stricter policy?}
The comparison in Table~\ref{tab:reach-only} holds the runs and reports of incomplete fixes fixed. It changes every \texttt{Volume} acceptance to an abstention. Let $v$ count these decisions and $e$ count their false acceptances. For $v>0$ the resulting change in Chow risk is
\[
 R_{\lambda}^{\mathrm{Reach}}-R_{\lambda}^{\mathrm{full}}
   = \frac{\lambda v-e}{N}.
\]
The break-even price of a review is $e/v$. This calculation compares two policies after Phase~3. The threshold in Table~\ref{tab:rq2-phases} instead compares applying Phase~3 with accepting every search miss that passes C1.

\begin{table}[htbp]
  \centering
  \caption{Full \tool{} (\texttt{Reach} + \texttt{Volume}) vs.\ \texttt{Reach}-only acceptance (DeepSeek, \%). Accepted risk is $N_{\mathrm{FA}}/|\mathcal{A}|$; total risk is $\mathrm{Risk}$ on $\Dtest$/$\Dext$ and $\mathrm{Risk}_{\mathrm{ev}}$ on $\Daug$; rightmost column gives $\lambda$ favoring \texttt{Reach}-only.}
  \label{tab:reach-only}
  \scriptsize
  \setlength{\tabcolsep}{2.2pt}
  \begin{tabular*}{\textwidth}{@{\extracolsep{\fill}} l rrr rrr c @{}}
    \toprule
    & \multicolumn{3}{c}{\textbf{Full \tool{} (\texttt{Reach} + \texttt{Volume})}} & \multicolumn{3}{c}{\textbf{\texttt{Reach}-Only Policy}} & \textbf{\texttt{Reach}-Only} \\
    \cmidrule(lr){2-4} \cmidrule(lr){5-7}
    \textbf{Benchmark \& Mode} & \textbf{Cov.\ $\phi$} & \textbf{Ref.-Valid Acc.} & \textbf{Acc.\ / Total Risk} & \textbf{Cov.\ $\phi$} & \textbf{Ref.-Valid Acc.} & \textbf{Acc.\ / Total Risk} & \textbf{Preferred $\lambda$} \\
    \midrule
    $\Dtest$ End-to-End ($r=3$) & 65.1 & 62.1 & 0.0 / 0.0  & 40.5 & 26.4 & 0.0 / 0.0  & -- \\
    $\Dtest$ Regression ($r=3$) & 75.4 & 69.0 & 7.7 / 5.4  & 42.9 & 27.6 & 0.0 / 0.0  & $\lambda < 0.12$ \\
    $\Daug$ End-to-End ($r=1$)  & 73.8 & 55.6 & 0.0 / 15.6 & 45.9 & 17.8 & 0.0 / 25.0 & --$^{\dagger}$ \\
    $\Daug$ Regression ($r=1$)  & 77.0 & 60.0 & 0.0 / 14.9 & 47.5 & 20.0 & 0.0 / 24.1 & --$^{\dagger}$ \\
    $\Dext$ End-to-End ($r=1$)  & 88.2 & 88.9 & 11.1 / 6.7 & 47.1 & 22.2 & 0.0 / 0.0  & $\lambda < 0.14$ \\
    $\Dext$ Regression ($r=1$)  & 100.0 & 100.0 & 20.0 / 14.3 & 50.0 & 37.5 & 0.0 / 0.0 & $\lambda < 0.29$ \\
    \bottomrule
  \end{tabular*}
  \par\smallskip
  \parbox{\textwidth}{\scriptsize $^{\dagger}$On $\Daug$, false acceptances stayed 0 (0/25, 0/27 $\to$ 0/8, 0/9 under \texttt{Reach}-only); because shared-sink witness errors stayed fixed as non-abstained decisions shrank, $\mathrm{Risk}_{\mathrm{lbl}}$ rose from 11.1\%/12.8\% to 17.9\%/20.7\%.}
\end{table}

On $\Dtest$ regression, the stricter policy sends 41 extra decisions for review. Five are false acceptances and 36 are reference-valid, giving $5/41 \simeq 0.12$. On $\Daug$ end-to-end, the stricter policy withdraws 17 reference-valid acceptances. All seven evidence errors in Table~\ref{tab:audit-example} remain, while the denominator falls from 45 to 28. This is why selective risk rises from $7/45$ to $7/28$ even as the policy accepts fewer patches. The change in denominator also explains why a zero observed error rate among accepted patches need not indicate low risk across all verdicts.

\section{Model Comparisons and Cost Accounting}
\label{app:cost}

\begin{table}[htbp]
  \centering
  \caption{End-to-end model comparison on $\Dtest$ using the first run for every model (\%). Detection and FAR use 13 incomplete fixes, valid acceptance uses 29 reference-valid patches, and abstention uses all 42 pairs.}
  \label{tab:model-single}
  \small
  \begin{tabular*}{\textwidth}{@{\extracolsep{\fill}}lrrrrr@{}}
    \toprule
    Model & Detection & FAR & Valid acc. & Abstention & Risk \\
    \midrule
    DeepSeek & 69.2 & 0.0 & 58.6 & 38.1 & 0.0 \\
    GLM & 61.5 & 0.0 & 44.8 & 50.0 & 0.0 \\
    MiniMax & 61.5 & 0.0 & 20.7 & 66.7 & 0.0 \\
    Qwen & 30.8 & 7.7 & 13.8 & 78.6 & 11.1 \\
    \bottomrule
  \end{tabular*}
\end{table}

\paragraph{Comparability across models.}
Only DeepSeek and GLM have repeated end-to-end measurements. Table~\ref{tab:model-single} uses their first runs for comparison with MiniMax and Qwen. The first GLM run made no false acceptance, while its three-run mean FAR was 5.1\%. GLM and MiniMax detected eight incomplete fixes each in their first runs, yet accepted 13 and six reference-valid patches, respectively. Their identical detection rates therefore mask different review workloads.

\begin{table}[htbp]
  \centering
  \caption{Mean time and cost per pair on $\Dtest$. The two DeepSeek end-to-end rows separate the first uncached run from the two subsequent cold starts. Input and output token counts use millions and thousands, respectively. Dashes indicate that the comparison reports time and cost only.}
  \label{tab:cost-details}
  \footnotesize
  \begin{tabular*}{\textwidth}{@{\extracolsep{\fill}}lrrrr@{}}
    \toprule
    Configuration & Minutes & Input (M) & Output (k) & USD \\
    \midrule
    \tool{} DeepSeek, end-to-end (run 1) & 24.5 & 7.87 & 477.7 & 4.89 \\
    \tool{} DeepSeek, end-to-end (runs 2--3) & 22.8 & 9.16 & 244.7 & 3.55 \\
    \tool{} DeepSeek, regression (runs 1--3) & 21.9 & 5.88 & 353.6 & 3.55 \\
    \tool{} GLM, end-to-end & 22.0 & 5.38 & 170.0 & 0.24 \\
    \tool{} GLM, regression & 22.4 & 4.04 & 143.2 & 0.18 \\
    \tool{} Qwen, uncapped & 82.7 & 2.18 & 192.5 & 8.75 \\
    \midrule
    Dual mini-SWE-agent (+diff) & 22.0 & -- & -- & 5.22 \\
    Dual mini-SWE-agent (+diff, official PoV) & 16.9 & -- & -- & 2.79 \\
    Dual OpenHands (+diff, official PoV) & 12.3 & -- & -- & 2.18 \\
    \bottomrule
  \end{tabular*}
\end{table}

\paragraph{Time and price.}
Table~\ref{tab:cost-details} separates wall-clock time from the token charges. The Qwen run was self-hosted without the 1,680\,s wall-clock cap. Its dollar figure uses proxy token prices. The model charges exclude the human time required to adjudicate a reported witness or review an abstention. The relative cost $\lambda$ used in the policy comparison expresses this latter trade-off in units of a decision error and has no direct conversion to a token price.

\end{document}